\documentclass[aps,pra,preprint,amsmath,amssymb,superscriptaddress,longbibliography]{revtex4-2}
\usepackage{graphicx}
\usepackage{color}
\usepackage{hyperref}

\hypersetup{
	colorlinks=true,      
	linkcolor=blue,       
	citecolor=blue,       
	urlcolor=blue,        
	pdfborder={0 0 0}     
}
\usepackage{orcidlink}
\usepackage{epstopdf}
\begin{document}

\title{Reshaping the brightness--purity trade-off of
	continuous single-photon sources via coherent shelving}

	\author{Yu-Mu Liu}
	\email[Corresponding author: ]{liuym@ahstu.edu.cn}
	\affiliation{School of Electrical and Electronic Engineering, Anhui Science and Technology University, Bengbu, Anhui 233000, China}

	\author{Qiu-Yun Yang}
	\affiliation{School of Electrical and Electronic Engineering, Anhui Science and Technology University, Bengbu, Anhui 233000, China}

	\author{Na Wang}
	\affiliation{School of Electrical and Electronic Engineering, Anhui Science and Technology University, Bengbu, Anhui 233000, China}

	\author{Ming-Lei Guo}
	\email[Corresponding author: ]{Guomlnj@163.com}
	\affiliation{School of Electrical and Electronic Engineering, Anhui Science and Technology University, Bengbu, Anhui 233000, China}

	\author{Hong-Fu Wang}
	\email[Corresponding author: ]{hfwang@ybu.edu.cn}
	\affiliation{Department of Physics, College of Science, Yanbian University, Yanji, Jilin 133002, China}
	\affiliation{Institute of Quantum Science and Technology, Yanbian University, Yanji, Jilin 133002, China}
	\affiliation{Institute for Interdisciplinary Quantum Information Technology, Jilin Engineering Normal University, Changchun, Jilin 130052, China}
	\affiliation{Jilin Engineering Laboratory for Quantum Information Technology, Changchun, Jilin 130052, China}

\begin{abstract}
	We propose a coherent shelving scheme that modifies the scaling of the brightness--purity trade-off in continuously driven single-photon sources based on three-body interactions.
	Coherent coupling to an auxiliary emitter state followed by dissipative relaxation suppresses premature recovery and enables higher-order suppression of multiphoton correlations at a given mean recovery time.
	This suppression persists over finite counting intervals, allowing faster recovery and stronger driving under stringent purity constraints.
	We obtain analytical expressions for the maximum brightness and reveal its cube-root scaling with the allowed finite-window second-order correlation in the ideal high-purity limit.
	Consequently, the brightness advantage of coherent shelving becomes increasingly pronounced as the purity requirement becomes more stringent.
	Coherent shelving also reduces the brightness loss associated with increasing the counting interval.
	Even in the presence of weak intrinsic emitter relaxation, coherent shelving can enhance the maximum brightness by more than an order of magnitude relative to direct relaxation and by nearly a factor of four relative to incoherent shelving under the same stringent purity constraint.
	Our results identify emitter recovery dynamics as an effective means of controlling the performance of continuous single-photon sources in the weak-coupling regime.
\end{abstract}


	\maketitle

\section{Introduction}\label{sec.1}
Single photons are essential resources for quantum communication, optical quantum computing, and quantum networks~\cite{2023NRP326,2025PRL210801,2024LSA150}.
High-purity single photons can be generated in various physical systems, including semiconductor quantum dots, solid-state color centers, and superconducting circuits~\cite{2025NP387,2026NCWcenter,2021npjQI140}.
Under continuous excitation, the interplay between excitation and relaxation governs the temporal structure of photon emission~\cite{2019PRX021016,2024PRB014109}.
The steady-state photon emission rate and the second-order correlation function characterize the source brightness and photon statistics, respectively~\cite{2019PRX021016,2024SR2684}.
Achieving high brightness while maintaining strong photon antibunching remains an important challenge in continuous single-photon generation.

Photon blockade provides an effective route to single-photon generation by suppressing multiphoton excitation in driven quantum systems~\cite{1997PRL1467,2020LPR1900279}.
Conventional photon blockade (CPB) originates from the anharmonicity of the energy spectrum and finds experimental realization in atom-cavity systems, semiconductor quantum dots, and superconducting circuits~\cite{2005Nature87,2008NP859,2011PRL243601}.
The realization of strong CPB generally requires a spectral anharmonicity exceeding the relevant linewidths.
In contrast, unconventional photon blockade (UPB) exploits destructive quantum interference between different excitation pathways to suppress two-photon excitation even in weakly nonlinear systems~\cite{2010PRL183601,2011PRA021802,2017PRA053810}.
UPB is experimentally accessible in both optical and microwave systems~\cite{2018PRL043601,2018PRL043602}, and parametric amplification offers additional control of photon antibunching~\cite{2025PRA043714,2026PRA013724}.
In typical coupled-cavity UPB schemes, strong photon antibunching occurs at low photon populations and over short time intervals~\cite{2015SR11223,2017PRA053810}.
Recent theoretical studies extend the accessible coupling regimes~\cite{2025PRL183601}, prolong photon antibunching~\cite{2026npjQI162,2026PRA013733}, and enhance the photon population and source brightness~\cite{2024OE17793,2025PRA033711}.
Nevertheless, in conventional implementations of CPB and UPB, increasing the driving strength to enhance photon emission generally weakens photon antibunching, giving rise to a trade-off between single-photon brightness and purity~\cite{2017PRA053810,2020LPR1900279}.

Higher-order light--matter interactions offer new possibilities for improving the performance of photon-blockade-based single-photon sources~\cite{2026PRXQ020349,2026arXiv2604.02314}.
One such mechanism relies on a three-body interaction between a cavity mode and two quantum emitters~\cite{2026arXiv2605.21942}.
In this scheme, photon creation is accompanied by the excitation of the first emitter and the deexcitation of the second emitter.
The excitation of the first emitter blocks subsequent photon generation through the three-body interaction.
In the weak-coupling regime, this mechanism allows the photon emission rate to increase over a broad range of driving strengths while maintaining strong photon antibunching~\cite{2026arXiv2605.21942}.
Continuous photon generation requires the first emitter to repeatedly recover to its ground state.
With direct relaxation, faster recovery facilitates repeated photon emission but also increases the probability of reopening the photon-generating channel before the intracavity photon escapes.
The resulting competition gives rise to a reset-induced brightness--purity trade-off.

Engineering the internal dynamics of quantum emitters provides an additional means of controlling photon statistics.
In pulsed quantum-dot sources, two-photon excitation of the biexciton followed by cascaded relaxation suppresses reexcitation, leading to a quadratic dependence of the multiphoton error on the excitation-pulse duration in the short-pulse limit~\cite{2018APL093106,2018npjQI43}.
In multilevel cavity-QED systems, coherent coupling between excited states also enables the suppression of decay-induced reexcitation while preserving the photon generation probability~\cite{2025PRR013251}.
Moreover, coherent drives and engineered dissipation enable controlled recovery of multilevel artificial atoms~\cite{2018PRL060502,2025PRApplied014012,2025PRApplied014013}.
These developments motivate the control of short-time recovery dynamics in continuously driven single-photon sources.
An important question is whether premature recovery can be suppressed without increasing the mean recovery time and how such control affects the brightness--purity trade-off.

In this work, we propose a coherent shelving scheme to improve the brightness--purity trade-off of continuously driven single-photon sources based on three-body interactions. Coherent coupling between the excited and auxiliary states of the first emitter, followed by dissipative relaxation to its ground state, suppresses premature recovery at a given mean recovery time. In the weak-driving and slow-recovery limits, our analytical results reveal linear, quadratic, and cubic scalings of multiphoton correlations with the inverse mean recovery time for direct relaxation, incoherent shelving, and coherent shelving, respectively. These scaling laws extend to finite counting intervals.
In the high-purity limit and in the absence of intrinsic relaxation, the maximum brightness exhibits linear, square-root, and cube-root scalings with the allowed finite-window second-order correlation for the three recovery schemes, respectively. Coherent shelving thus enables faster recovery and stronger driving under stringent purity requirements and reduces the brightness loss associated with increasing the counting interval.
We further show that a substantial brightness enhancement persists in the presence of intrinsic emitter relaxation.
Our results establish short-time recovery dynamics as an important degree of freedom for controlling the brightness--purity trade-off of continuous single-photon sources in the weak-coupling regime.

The remainder of this paper is organized as follows.
In Sec.~\ref{sec:model}, we introduce the theoretical model and describe the coherent-shelving mechanism.
In Sec.~\ref{sec:reset}, we investigate the recovery dynamics and multiphoton correlations.
In Sec.~\ref{sec:brightness}, we analyze the scaling of the brightness--purity trade-off.
In Sec.~\ref{sec:intrinsic}, we examine the limitations imposed by intrinsic emitter relaxation.
Finally, we summarize our main findings in Sec.~\ref{sec.6}.
\section{Model and Coherent-Shelving Mechanism}
\label{sec:model}
We consider a cavity-QED system consisting of a single cavity mode and two quantum emitters. The first emitter has three states $|g_1\rangle$, $|e_1\rangle$, and $|f_1\rangle$, while the second is a two-level system with states $|g_2\rangle$ and $|e_2\rangle$. Setting $\hbar=1$, the free Hamiltonian is $H_0=\omega_a a^\dagger a+\omega_1|e_1\rangle\langle e_1|+\omega_f|f_1\rangle\langle f_1|+\omega_2\sigma_2^+\sigma_2^-$, where $a$ is the annihilation operator of the cavity mode with frequency $\omega_a$, $\omega_1$ and $\omega_f$ are the excitation energies of the first emitter relative to $|g_1\rangle$, and $\omega_2$ is the transition frequency of the second emitter. The photon-generating three-body interaction is described by~\cite{2026arXiv2605.21942,2016PRA052119,2019npjQI100}
\begin{equation}
	H_3=J\left(
	a^\dagger|e_1\rangle\langle g_1|\sigma_2^-
	+\mathrm{H.c.}
	\right),
	\label{eq:H3}
\end{equation}
where $\sigma_2^-=|g_2\rangle\langle e_2|$ and $J$ denotes the three-body coupling strength. Under the resonance condition $\omega_2=\omega_a+\omega_1$, this interaction couples the states $|n-1,g_1,e_2\rangle$ and $|n,e_1,g_2\rangle$, where $n\geq1$ is the cavity photon number in the latter state. To sustain photon emission, a coherent field is applied to the second emitter. A resonant coherent drive couples the states $|e_1\rangle$ and $|f_1\rangle$ of the first emitter.

\begin{figure}[t]
	\centering
	\includegraphics[width=0.85\linewidth]{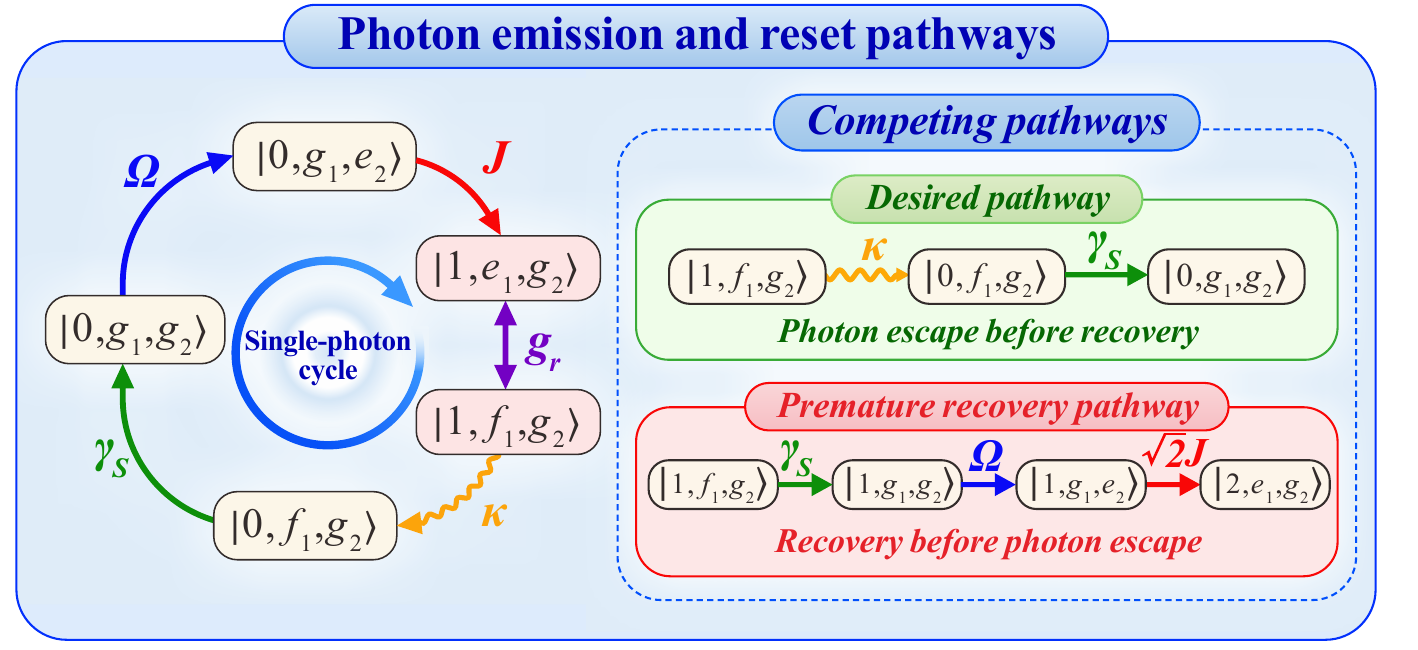}
\caption{Photon emission and competing reset pathways
	in the coherent-shelving scheme.
	The left part illustrates a single-photon emission
	cycle.
	The right part shows two competing pathways
	originating from $|1,f_1,g_2\rangle$.
	Along the desired pathway, the cavity photon escapes
	before recovery of the first emitter.
	Along the premature recovery pathway, the first
	emitter recovers before photon escape, allowing
	the generation of a second cavity photon.}
	\label{fig:1}
\end{figure}

In the frame rotating with $H_0$, with both driving fields resonant with their respective transitions, the total Hamiltonian under the rotating-wave approximation reads~\cite{2020PRL093603,2023OE36796}
\begin{equation}
	H_{\mathrm{tot}}=H_3+g_r\left(
	|f_1\rangle\langle e_1|+\mathrm{H.c.}
	\right)+i\Omega(\sigma_2^+-\sigma_2^-),
	\label{eq:Htot}
\end{equation}
where $g_r$ denotes the coherent coupling strength between $|e_1\rangle$ and $|f_1\rangle$, and $\Omega$ is the driving strength of the second emitter.

Starting from $|0,g_1,g_2\rangle$, the coherent drive excites the second emitter to $|0,g_1,e_2\rangle$, which is coupled to $|1,e_1,g_2\rangle$ through the three-body interaction.
Further driving can populate $|1,e_1,e_2\rangle$, but the photon-generating operator $a^\dagger|e_1\rangle\langle g_1|\sigma_2^-$ requires the first emitter to occupy $|g_1\rangle$~\cite{2026arXiv2605.21942}.
Further photon generation through $H_3$ is therefore forbidden when the first emitter occupies $|e_1\rangle$ or $|f_1\rangle$, which are coherently coupled by $g_r$.
The auxiliary state plays a role analogous to a shelving state in atomic fluorescence~\cite{1987PRA198}.
We refer to the coherent coupling of the first emitter to the auxiliary state $|f_1\rangle$ as coherent shelving.
As illustrated in Fig.~\ref{fig:1}, two representative competing pathways emerge from $|1,f_1,g_2\rangle$.
Along the desired pathway, the cavity photon escapes at rate $\kappa$, leaving $|0,f_1,g_2\rangle$, and an engineered $|f_1\rangle\to|g_1\rangle$ relaxation channel at effective rate $\gamma_s$ restores the initial state.
Along the premature recovery pathway, relaxation occurs while the cavity photon remains, returning the first emitter to $|g_1\rangle$.
Subsequent driving can then populate $|1,g_1,e_2\rangle$, allowing a second photon to be generated through the three-body interaction with a matrix element $\sqrt{2}J$.
Consequently, the competition between cavity photon escape and relaxation of the first emitter governs the probability of premature recovery, i.e., recovery before the cavity photon escapes, and hence the resulting multiphoton errors.
In the shelving-assisted recovery process, population is first transferred coherently from $|e_1\rangle$ to $|f_1\rangle$ before relaxation through the engineered channel, thereby suppressing the early reopening of the photon-generating channel.

\section{Recovery Dynamics and Multiphoton Correlations}
\label{sec:reset}
We now examine how the coherent coupling $g_r$ and the relaxation rate $\gamma_s$ determine the recovery of the photon-generating transition and the resulting multiphoton correlations.
The dissipative dynamics are governed by the Lindblad master equation~\cite{1976CMP119,2023PRA063701}
\begin{equation}
	\begin{aligned}
		\dot{\rho}={}&-i[H_{\mathrm{tot}},\rho]
		+\kappa\mathcal{D}[a]\rho
		+\gamma_2\mathcal{D}[\sigma_2^-]\rho\\
		&+\gamma_s\mathcal{D}[|g_1\rangle\langle f_1|]\rho
		+\gamma_1\mathcal{D}[|g_1\rangle\langle e_1|]\rho,
	\end{aligned}
	\label{eq:master}
\end{equation}
where $\mathcal{D}[O]\rho=O\rho O^\dagger-\{O^\dagger O,\rho\}/2$ is the Lindblad dissipator.
Here, $\kappa$ and $\gamma_2$ denote the decay rates of the cavity mode and the second emitter, respectively.
The effective relaxation rate $\gamma_s$ describes the transition $|f_1\rangle\to|g_1\rangle$, while $\gamma_1$ accounts for the direct relaxation $|e_1\rangle\to|g_1\rangle$.
Such an effective relaxation channel can be engineered in superconducting circuits by microwave-induced coupling of the second excited state of a transmon to its ground state through a rapidly decaying auxiliary resonator~\cite{2018PRL060502}.

We obtain the steady-state density matrix $\rho_s$ numerically from the master equation.
For analytical insight, we expand the steady-state density matrix in powers of the driving strength in the weak-driving limit~\cite{2014SR4887} and retain the excitation sectors contributing to the leading single- and two-photon populations.
To characterize the photon statistics, we employ the equal-time second-order correlation function $g^{(2)}(0)=\langle a^\dagger a^\dagger aa\rangle/\langle a^\dagger a\rangle^2$~\cite{2023OE12847}, where the expectation values are evaluated in the steady state. A value of $g^{(2)}(0)$ approaching zero indicates strong photon antibunching.
The photon emission rate is given by $S=\kappa\langle a^\dagger a\rangle$.

We first examine the isolated recovery dynamics of the first emitter, initially prepared in $|e_1\rangle$.
The coherent coupling $g_r$ induces transitions of the first emitter between $|e_1\rangle$ and $|f_1\rangle$, while relaxation at rate $\gamma_s$ transfers population irreversibly from $|f_1\rangle$ to $|g_1\rangle$.
For $\gamma_1=0$, we define the mean recovery time $\tau$ as the average time required for the first emitter to reach $|g_1\rangle$ from its initial state $|e_1\rangle$.
Using the quantum-jump approach~\cite{1992PRL580}, we obtain (see Appendix~\ref{app:reset})
\begin{equation}
	\tau=\frac{2}{\gamma_s}+\frac{\gamma_s}{4g_r^2}.
	\label{eq:tau}
\end{equation}
The probability of recovering the photon-generating transition before a cavity photon escapes depends on the short-time dynamics of this relaxation process.

To identify the role of coherent shelving, we compare three reset processes with the same mean recovery time $\tau$.
In coherent shelving, the first emitter follows $|e_1\rangle\overset{g_r}{\longleftrightarrow}|f_1\rangle\xrightarrow{\gamma_s}|g_1\rangle$, with $\gamma_1=0$, $g_r=3/(2\tau)$, and $\gamma_s=3/\tau$, satisfying Eq.~\eqref{eq:tau}.
In the direct-relaxation reference, the recovery proceeds through $|e_1\rangle\xrightarrow{\gamma_1}|g_1\rangle$, with $\gamma_1=1/\tau$ and $g_r=\gamma_s=0$.
The auxiliary state remains unoccupied in this reference.
In the incoherent-shelving reference, the recovery follows $|e_1\rangle\xrightarrow{\gamma_s}|f_1\rangle\xrightarrow{\gamma_s}|g_1\rangle$, with both transitions occurring at rate $\gamma_s=2/\tau$ and $g_r=\gamma_1=0$.
For this reference, an additional dissipative term $\gamma_s\mathcal{D}[|f_1\rangle\langle e_1|]\rho$ is included in Eq.~\eqref{eq:master}.
All other system parameters are kept unchanged.

Although these three processes have the same mean recovery time, their short-time recovery probabilities differ.
Let $P_j(t)$ denote the probability that the first emitter, initially in $|e_1\rangle$, completes its recovery to $|g_1\rangle$ within time $t$ under the isolated recovery dynamics, where $j=\mathrm{D,I,C}$ labels direct relaxation, incoherent shelving, and coherent shelving, respectively.
For $t\ll\tau$, we obtain $P_{\mathrm D}(t)\simeq t/\tau$, $P_{\mathrm I}(t)\simeq 2(t/\tau)^2$, and $P_{\mathrm C}(t)\simeq (9/4)(t/\tau)^3$.
The linear and quadratic behaviors arise from one and two successive irreversible transitions, respectively.
In coherent shelving, the population of $|f_1\rangle$ initially grows quadratically in time through coherent coupling, resulting in a cubic dependence of the recovery probability.
Thus, coherent shelving suppresses early recovery without increasing the mean recovery time.

\begin{figure}[t]
	\centering
	\includegraphics[width=0.48\linewidth]{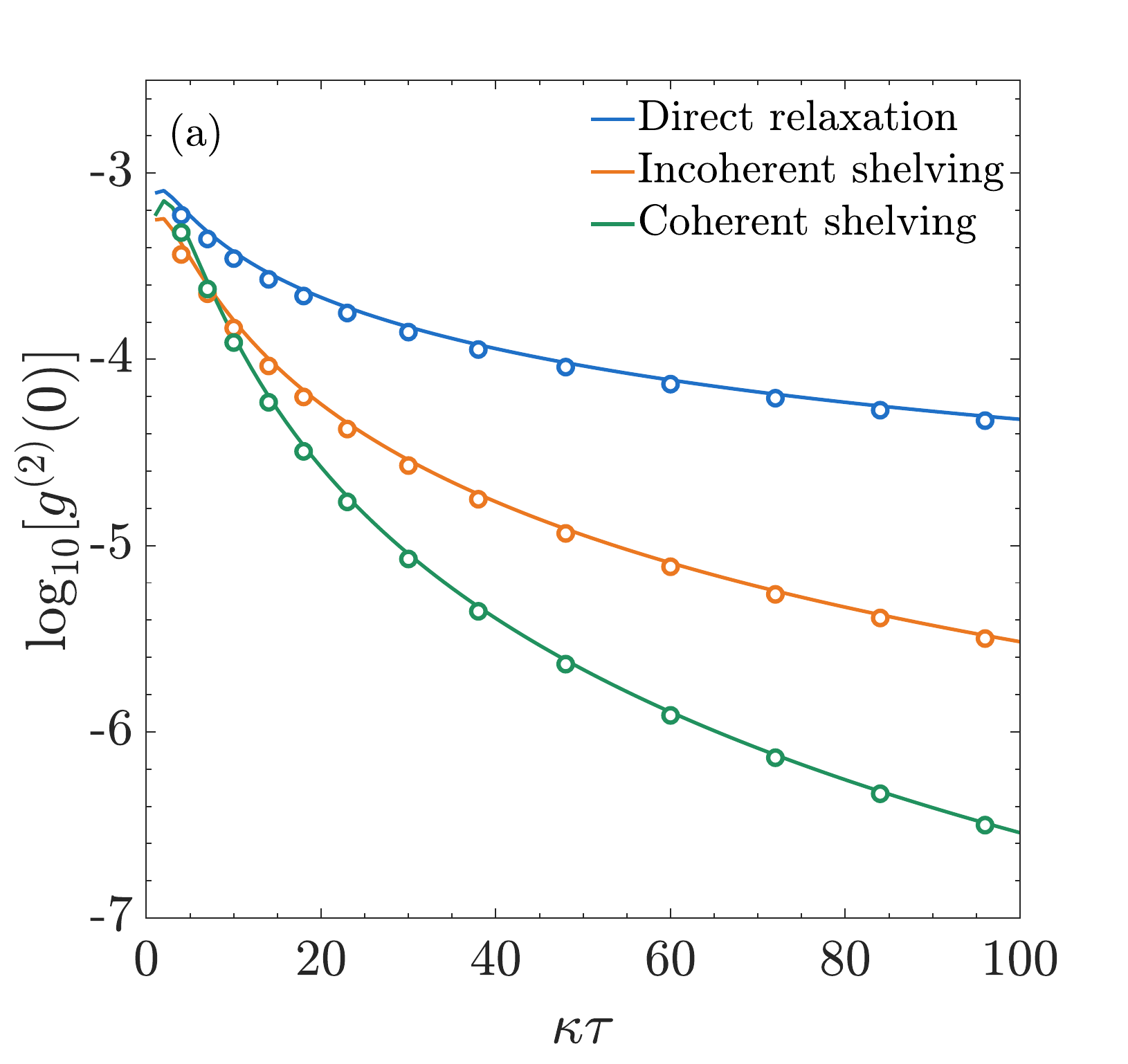}
	\hfill
	\includegraphics[width=0.48\linewidth]{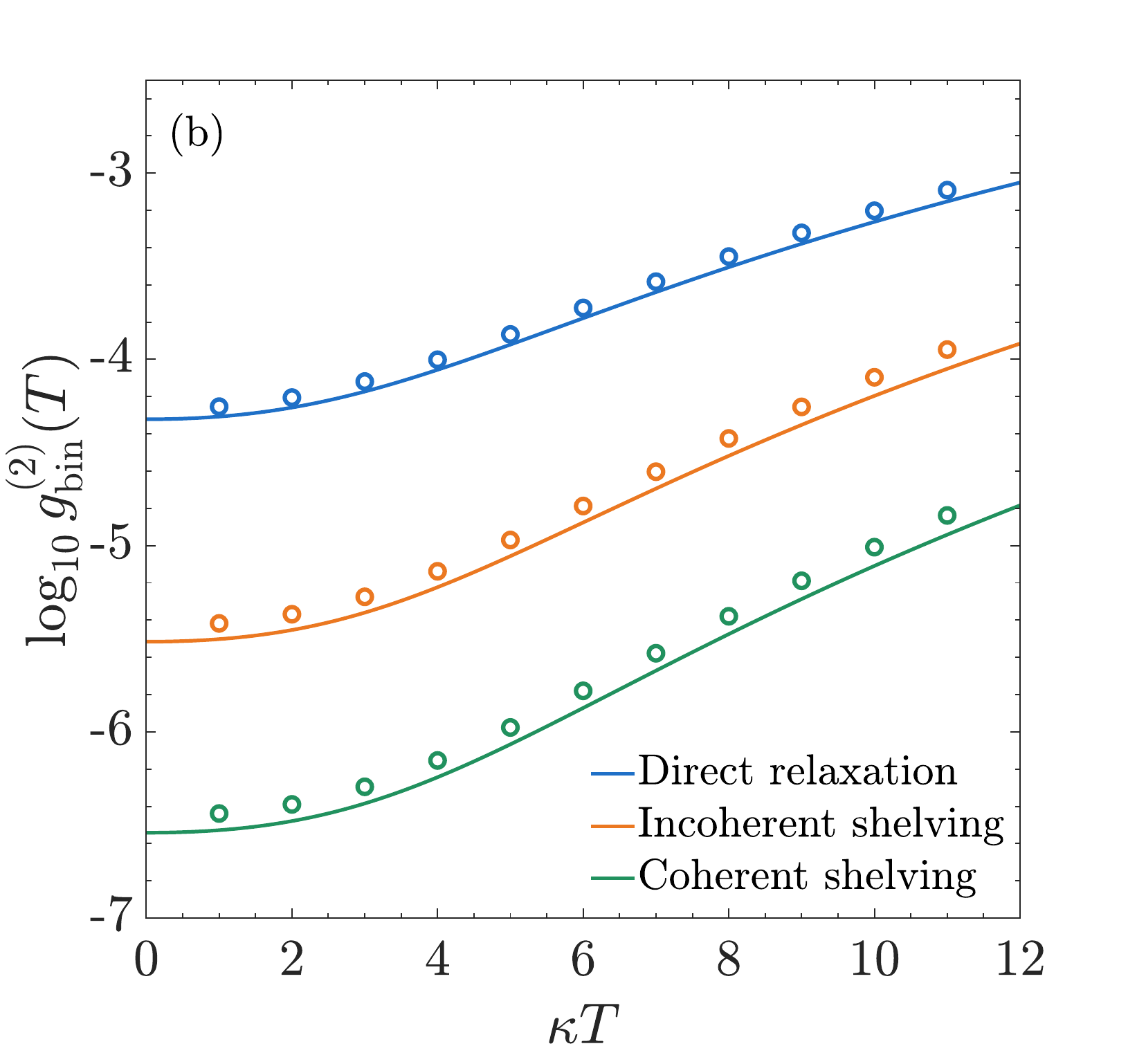}
\caption{Second-order correlations for the three reset processes.
	(a) $\log_{10}g^{(2)}(0)$ as a function of $\kappa\tau$.
	(b) $\log_{10}g_{\mathrm{bin}}^{(2)}(T)$ as a function
	of $\kappa T$ for $\kappa\tau=100$.
	The solid lines represent the numerical results,
	while the open circles in (a) and (b) represent
	the weak-driving and asymptotic analytical results,
	respectively.
	The other parameters are $J=0.1\kappa$,
	$\gamma_2=0.01\kappa$, and $\Omega=0.005\kappa$.}
	\label{fig:2}
\end{figure}

Figure~\ref{fig:2}(a) shows the equal-time second-order
correlation function $g^{(2)}(0)$ as a function of $\kappa\tau$
for the three reset processes. For sufficiently large
$\kappa\tau$, coherent shelving yields a smaller
$g^{(2)}(0)$ than the two reference processes, with a more
rapid decrease as $\kappa\tau$ increases.
The analytical results obtained in the weak-driving limit
agree well with the numerical results.
To understand the different suppression behaviors, we
further expand the weak-driving analytical results in
the limit $\kappa\tau\gg1$ and obtain
(see Appendix~\ref{app:B})
\begin{equation}
	\begin{aligned}
		g_{\mathrm D}^{(2)}(0)&\simeq
		\frac{C_{\mathrm D}}{\kappa\tau},\\
		g_{\mathrm I}^{(2)}(0)&\simeq
		\frac{C_{\mathrm I}}{(\kappa\tau)^2},\\
		g_{\mathrm C}^{(2)}(0)&\simeq
		\frac{C_{\mathrm C}}{(\kappa\tau)^3},
	\end{aligned}
	\label{eq:g2_reset_scaling}
\end{equation}
where the dimensionless coefficients $C_j$ depend on
$J/\kappa$ and $\gamma_2/\kappa$.
Since premature recovery reopens the photon-generating
channel before the first photon escapes, these scaling
laws reflect the different short-time recovery dynamics
of the three processes.

While $g^{(2)}(0)$ characterizes equal-time photon correlations,
photon counting over a finite interval also includes photon pairs
separated in time. Let $N_T$ denote the number of photons emitted
through the cavity decay channel during a counting interval of
duration $T$. For stationary emission, the normalized second
factorial moment of the photon counts is given by~\cite{2012JMO1002}
\begin{equation}
	g_{\mathrm{bin}}^{(2)}(T)
	=\frac{\langle N_T(N_T-1)\rangle}{\langle N_T\rangle^2}
	=\frac{2}{T^2}\int_0^T(T-t)g^{(2)}(t)\,dt,
	\label{eq:g2bin}
\end{equation}
where $g^{(2)}(t)=
\langle a^\dagger(0)a^\dagger(t)a(t)a(0)\rangle/
\langle a^\dagger a\rangle^2$
is the time-delayed second-order correlation function,
calculated using the quantum regression theorem~\cite{1963PR2342,2024PRXQ020202}.

As shown in Fig.~\ref{fig:2}(b), $g_{\mathrm{bin}}^{(2)}(T)$
increases with $T$ for all three reset processes.
Nevertheless, coherent shelving maintains the lowest
$g_{\mathrm{bin}}^{(2)}(T)$ throughout the range considered.
In the joint limit $\Omega/\kappa\ll1$ and $\kappa\tau\gg1$,
with $\Omega^2\tau/\kappa$ held fixed, we obtain
(see Appendix~\ref{app:C})
\begin{equation}
	g_{\mathrm{bin},j}^{(2)}(T)\simeq
	\frac{F_j(T)}{(\kappa\tau)^{r_j}(1-S\tau)},
	\label{eq:g2bin_scaling}
\end{equation}
where $r_{\mathrm D}=1$, $r_{\mathrm I}=2$, and
$r_{\mathrm C}=3$, and the dimensionless functions
$F_j(T)$ depend on $J$, $\kappa$, $\gamma_2$, and $T$.
The analytical results, obtained using the emission
rate given by Eq.~\eqref{eq:brightness_asymptotic},
agree well with the numerical results in
Fig.~\ref{fig:2}(b).
At fixed $T$ and $\Omega^2\tau/\kappa$,
Eq.~\eqref{eq:g2bin_scaling} gives
$g_{\mathrm{bin},j}^{(2)}(T)\propto
(\kappa\tau)^{-r_j}$, extending the suppression
scaling in Eq.~\eqref{eq:g2_reset_scaling}
to finite counting intervals.
At $\kappa T=10$, coherent shelving reduces
$g_{\mathrm{bin}}^{(2)}(T)$ by factors of approximately
$70$ and $8$ relative to direct relaxation and incoherent
shelving, respectively.
\section{Brightness--Purity Scaling}
\label{sec:brightness}
Increasing the mean recovery time $\tau$ suppresses multiphoton correlations but can also limit the source
	brightness. We therefore examine whether coherent shelving
	can enhance the brightness under the same constraint on
	multiphoton correlations.
	For a given counting interval $T$, we maximize
	the photon emission rate $S$ by varying $\Omega$
	and $\tau$ under the condition
	$g_{\mathrm{bin}}^{(2)}(T)\leq\epsilon$,
	where $\epsilon$ denotes the upper bound on the
	finite-window second-order correlation.
	The resulting maximum emission rate is denoted
	by $S_{\max}$.

\begin{figure}[t]
	\centering
	\includegraphics[width=0.48\linewidth]{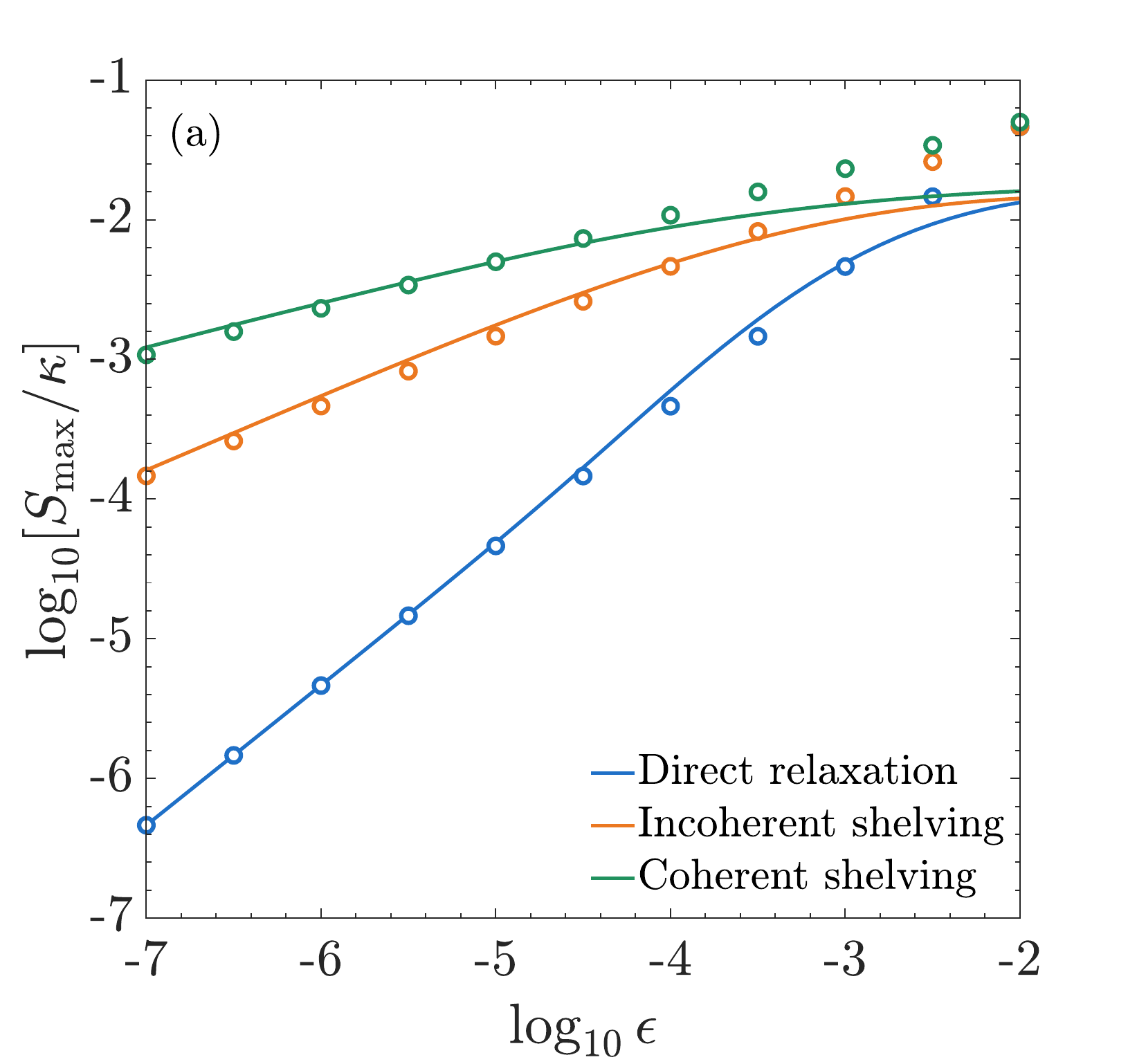}
	\hfill
	\includegraphics[width=0.48\linewidth]{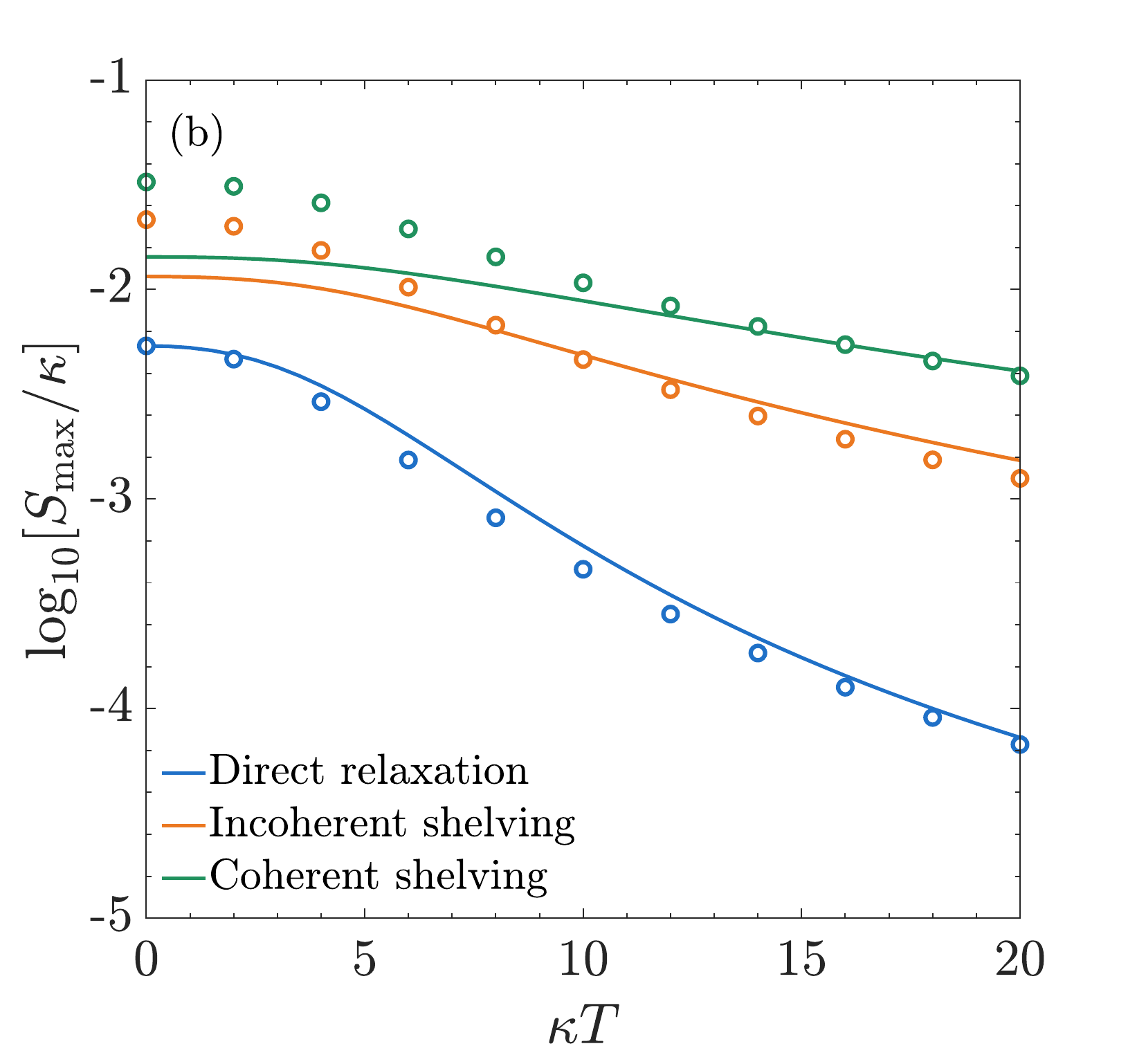}
\caption{Maximum brightness under the constraint
	$g_{\mathrm{bin}}^{(2)}(T)\leq\epsilon$
	for the three reset processes.
	(a) $\log_{10}[S_{\max}/\kappa]$ as a function
	of $\log_{10}\epsilon$ for $\kappa T=10$.
	(b) $\log_{10}[S_{\max}/\kappa]$ as a function
	of $\kappa T$ for $\epsilon=10^{-4}$.
	The solid lines and open circles represent
	the numerical and asymptotic analytical results,
	respectively.
	The parameters $\Omega$ and $\tau$ are optimized
	numerically, with their asymptotic optimal values
	given by Eq.~\eqref{eq:optimal_parameters}.
	The other parameters are $J=0.1\kappa$
	and $\gamma_2=0.01\kappa$.}
	\label{fig:3}
\end{figure}

Figure~\ref{fig:3}(a) shows the maximum brightness $S_{\rm{max}}$
as a function of $\epsilon$ for $\kappa T=10$.
As $\epsilon$ decreases, the maximum brightness decreases
for all three processes, but the relative advantage of
coherent shelving becomes increasingly pronounced.
In the joint limit $\Omega/\kappa\ll1$ and $\kappa\tau\gg1$,
we obtain (see Appendix~\ref{app:C})
\begin{equation}
	\begin{aligned}
		\frac{S_{\max,\mathrm D}}{\kappa}
		&\simeq\frac{\epsilon}{4F_{\mathrm D}(T)},\\
		\frac{S_{\max,\mathrm I}}{\kappa}
		&\simeq\frac{2}{3}
		\sqrt{\frac{\epsilon}{3F_{\mathrm I}(T)}},\\
		\frac{S_{\max,\mathrm C}}{\kappa}
		&\simeq\frac{3}{4}
		\sqrt[3]{\frac{\epsilon}{4F_{\mathrm C}(T)}}.
	\end{aligned}
	\label{eq:brightness_scaling}
\end{equation}
The analytical expressions reproduce the distinct slopes
of the numerical curves in the high-purity regime,
while deviations become appreciable at larger $\epsilon$.

The different scaling behaviors in
Eq.~\eqref{eq:brightness_scaling} originate from the
different orders of multiphoton suppression revealed
by Eq.~\eqref{eq:g2bin_scaling}.
For a given emission rate $S$, increasing $\tau$
suppresses premature recovery but reduces the
probability $1-S\tau$ that the photon-generating channel
is available.
According to Eq.~\eqref{eq:g2bin_scaling}, the latter
enhances the normalized photon-counting correlations
through the factor $1/(1-S\tau)$.
The competition between these two effects determines
the optimal recovery time, at which
$S_{\max,\mathrm D}\tau\simeq1/2$,
$S_{\max,\mathrm I}\tau\simeq2/3$, and
$S_{\max,\mathrm C}\tau\simeq3/4$
in the joint limit.
According to Eq.~\eqref{eq:optimal_parameters},
the optimal recovery time and driving strength
scale as $\tau_{\mathrm{opt},j}\propto\epsilon^{-1/r_j}$
and $\Omega_{\mathrm{opt},j}\propto\epsilon^{1/(2r_j)}$,
respectively.
Coherent shelving therefore allows faster recovery
and stronger driving under stringent constraints
on multiphoton correlations.
For a fixed counting interval $T$, the resulting brightness
enhancements follow
$S_{\max,\mathrm C}/S_{\max,\mathrm D}
\propto\epsilon^{-2/3}$ and
$S_{\max,\mathrm C}/S_{\max,\mathrm I}
\propto\epsilon^{-1/6}$ in the high-purity limit.
Thus, coherent shelving modifies the scaling of the
brightness--purity trade-off, leading to an increasingly
pronounced brightness enhancement as $\epsilon$ decreases.

Figure~\ref{fig:3}(b) shows the maximum brightness $S_{\rm{max}}$
as a function of $\kappa T$ for $\epsilon=10^{-4}$.
As $T$ increases, photon pairs with larger temporal
separations contribute to the finite-window correlations.
To satisfy the same correlation constraint, longer
recovery times and weaker driving fields are required,
resulting in a decrease in the maximum brightness.
According to Eq.~\eqref{eq:brightness_scaling},
the dependence of the maximum brightness on $T$
is governed by $[F_j(T)]^{-1/r_j}$.
The higher-order suppression of multiphoton correlations
in coherent shelving allows shorter recovery times
and thus higher brightness as $T$ increases.
At $\kappa T=20$, coherent shelving retains approximately
$29\%$ of its brightness in the limit $T\to0$,
compared with $1.35\%$ and $13\%$ for direct relaxation
and incoherent shelving, respectively.
These results demonstrate that coherent shelving
reduces the brightness loss associated with increasing
the counting interval.

Taken together, Figs.~\ref{fig:3}(a) and \ref{fig:3}(b)
show that coherent shelving enhances the maximum brightness
over a broad range of correlation constraints and counting
intervals. The modification of the brightness--purity
scaling enables a particularly pronounced brightness
enhancement under stringent purity requirements.

\section{Limits from Intrinsic Emitter Relaxation}
\label{sec:intrinsic}
We now examine the effect of intrinsic relaxation $\gamma_{1}$ of
the first emitter on the photon statistics and source
brightness. In the two shelving processes, direct
relaxation from $|e_1\rangle$ to $|g_1\rangle$ bypasses
the auxiliary state $|f_1\rangle$ and can reopen the
photon-generating channel before the cavity photon
escapes. We include the same intrinsic relaxation
rate $\gamma_1$ in all three reset processes while
retaining the engineered reset parameters specified
in Sec.~\ref{sec:reset}. The total direct relaxation
rate is then $1/\tau+\gamma_1$ for direct relaxation
and $\gamma_1$ for the two shelving processes.
Here, $\tau$ denotes the mean recovery time in the
absence of intrinsic relaxation.

\begin{figure}[t]
	\centering
	\includegraphics[width=0.48\linewidth]{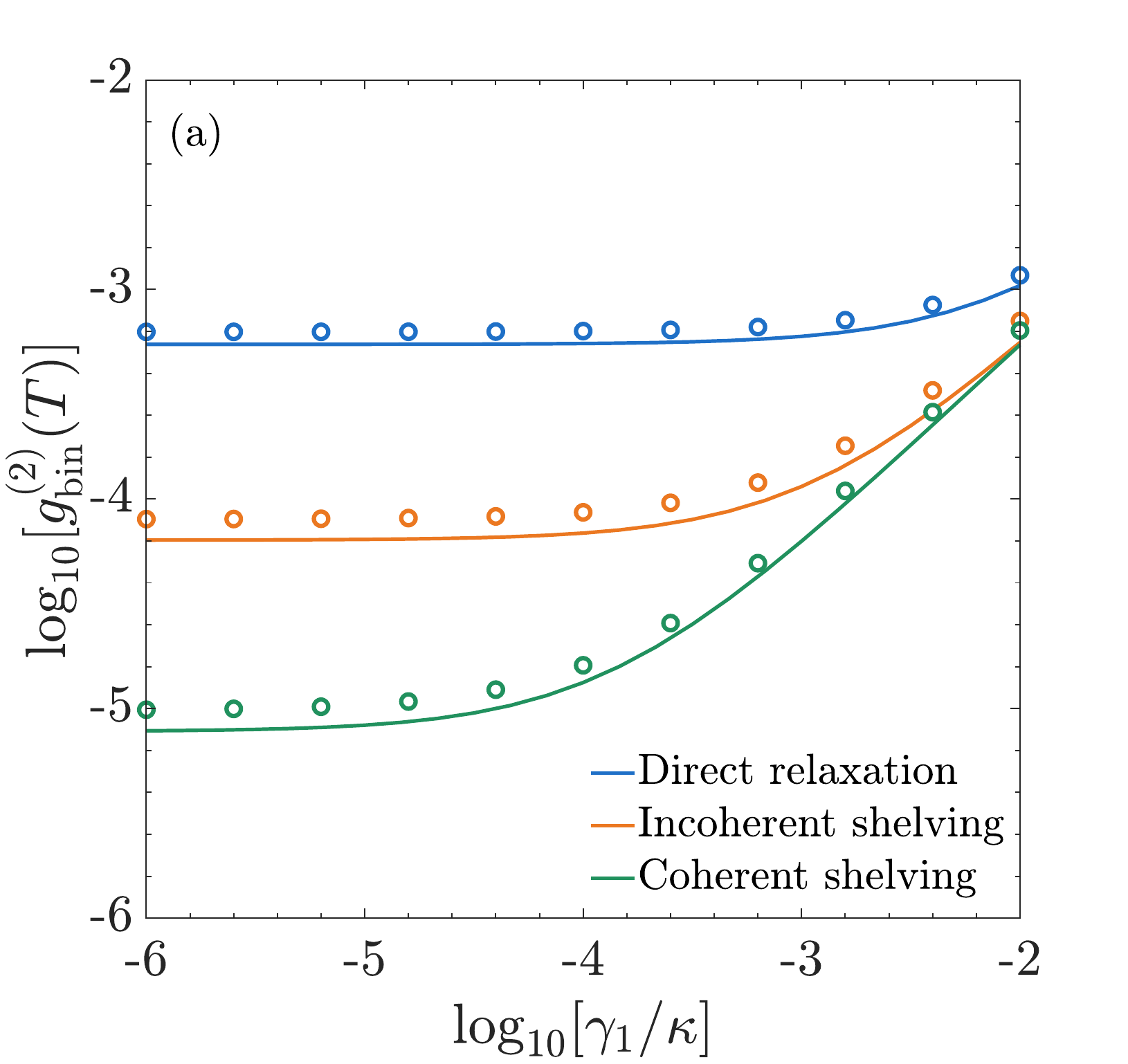}
	\hfill
	\includegraphics[width=0.48\linewidth]{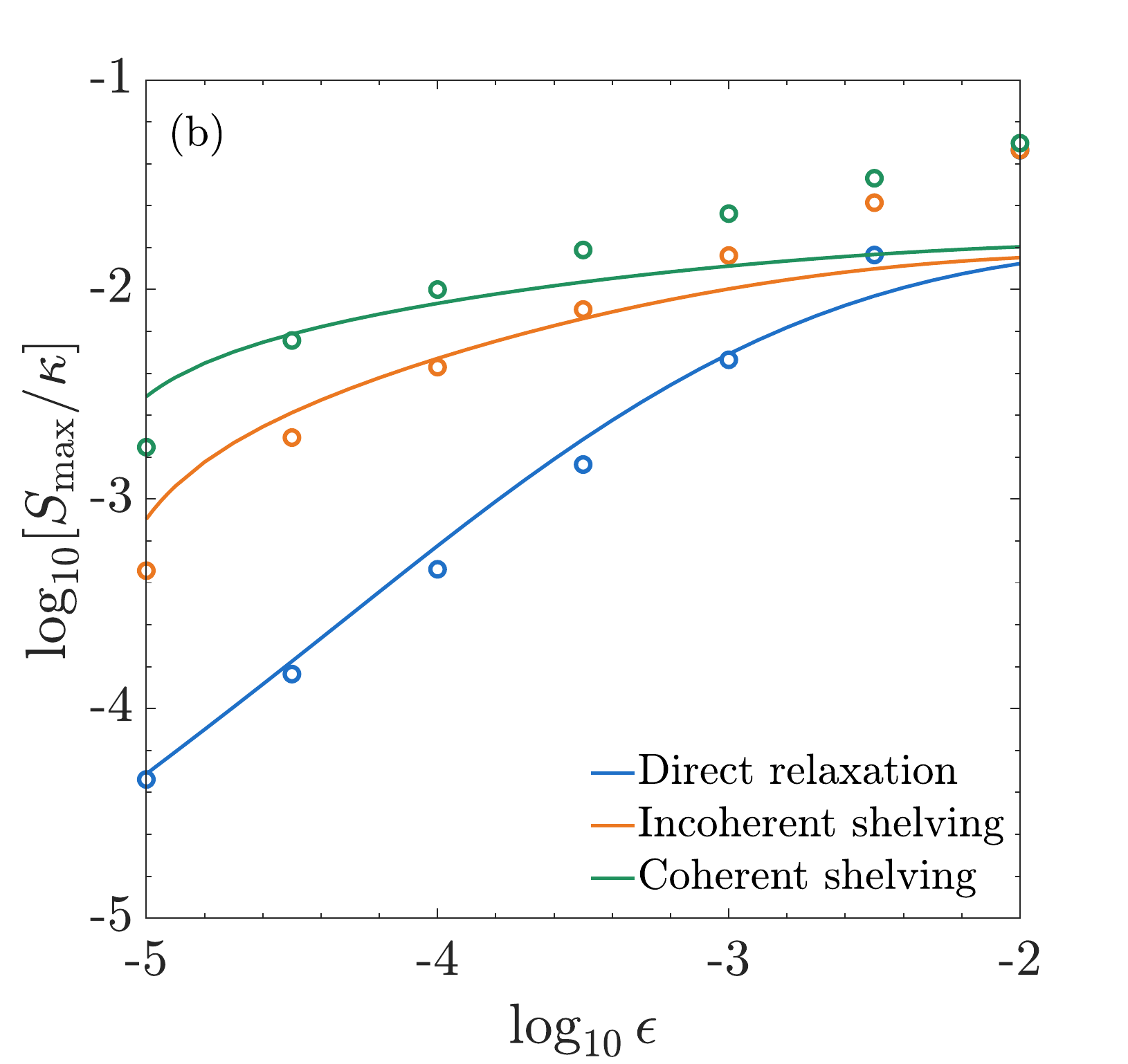}
\caption{Effect of intrinsic relaxation on finite-window
	correlations and maximum brightness for the three
	reset processes.
	(a) $\log_{10}[g_{\mathrm{bin}}^{(2)}(T)]$
	as a function of $\log_{10}[\gamma_1/\kappa]$
	for $\Omega=0.005\kappa$ and $\kappa\tau=100$.
	(b) $\log_{10}[S_{\max}/\kappa]$ as a function
	of $\log_{10}\epsilon$ for $\gamma_1=10^{-4}\kappa$.
	The solid lines and open circles represent
	the numerical and asymptotic analytical results,
	respectively.
	In (b), the parameters $\Omega$ and $\tau$ are optimized
	numerically under the constraint $g_{\mathrm{bin}}^{(2)}(T)\leq\epsilon$,
	with their asymptotic optimal values given by
	Eqs.~\eqref{eq:optimal_recovery_intrinsic_D}--\eqref{eq:optimal_drive_intrinsic_D}
	and \eqref{eq:optimal_recovery_intrinsic}--\eqref{eq:optimal_drive_intrinsic}.
	The other parameters are $J=0.1\kappa$,
	$\gamma_2=0.01\kappa$, and $\kappa T=10$.}
	\label{fig:4}
\end{figure}

Figure~\ref{fig:4}(a) shows the finite-window
second-order correlation as a function of $\gamma_1/\kappa$
for the three reset processes.
At small $\gamma_1$, the correlations approach those
obtained in the absence of intrinsic relaxation.
As $\gamma_1$ increases, the correlations for both
shelving processes increase markedly and their
difference gradually decreases.
Within the joint approximation considered in
Appendix~\ref{app:C}, with $\gamma_1\tau\ll1$ for
the two shelving processes, we obtain
(see Appendix~\ref{app:D})
\begin{equation}
	\begin{aligned}
		g_{\mathrm{bin,D}}^{(2)}(T)
		&\simeq
		\frac{F_{\mathrm D}(T)}{\kappa\tau}
		[1+(S_0+\gamma_1)\tau],\\
		g_{\mathrm{bin,I}}^{(2)}(T)
		&\simeq
		(1+S_0\tau)
		\left[
		\frac{F_{\mathrm I}(T)}{(\kappa\tau)^2}
		+\frac{\gamma_1}{\kappa}F_{\mathrm D}(T)
		\right],\\
		g_{\mathrm{bin,C}}^{(2)}(T)
		&\simeq
		(1+S_0\tau)
		\left[
		\frac{F_{\mathrm C}(T)}{(\kappa\tau)^3}
		+\frac{\gamma_1}{\kappa}F_{\mathrm D}(T)
		\right].
	\end{aligned}
	\label{eq:g2bin_intrinsic}
\end{equation}
Here, $S_0=16\kappa J^2\Omega^2/(4J^2+\kappa\gamma_2)^2$
denotes the weak-driving emission rate for unit
population of the ground state $|g_1\rangle$.
For both shelving processes, intrinsic relaxation
introduces an additional contribution linear in
$\gamma_1/\kappa$.
This contribution becomes comparable to the intrinsic-relaxation-free
correlation at $\gamma_1/\kappa\simeq
F_j(T)/[F_{\mathrm D}(T)(\kappa\tau)^{r_j}]$
for $j=\mathrm{I,C}$.
Owing to the cubic suppression of multiphoton
correlations, this crossover occurs at a smaller
$\gamma_1$ for coherent shelving.
The common contribution from intrinsic relaxation
thus limits the advantage of coherent shelving
as $\gamma_1$ increases.

Figure~\ref{fig:4}(b) shows the maximum brightness
as a function of $\epsilon$ for $\gamma_1=10^{-4}\kappa$.
Compared with Fig.~\ref{fig:3}(a), the reduction
in maximum brightness due to intrinsic relaxation
is particularly pronounced at small $\epsilon$
for the two shelving processes.
We define $\epsilon_0=F_{\mathrm D}(T)\gamma_1/\kappa$
as the characteristic correlation scale introduced by
intrinsic relaxation.
For direct relaxation, applying the joint approximation
(see Appendix~\ref{app:D}) to the total relaxation rate
$1/\tau+\gamma_1$ yields
\begin{equation}
	\frac{S_{\max,\mathrm D}}{\kappa}\simeq
	\begin{cases}
		\dfrac{\epsilon}{4F_{\mathrm D}(T)},
		& \epsilon\geq 2\epsilon_0,\\[8pt]
		\dfrac{\gamma_1}{\kappa}
		\left(1-\dfrac{\epsilon_0}{\epsilon}\right),
		& \epsilon_0<\epsilon<2\epsilon_0.
	\end{cases}
	\label{eq:brightness_intrinsic_D}
\end{equation}
For $\epsilon\geq 2\epsilon_0$, reducing the engineered
relaxation rate $1/\tau$ maintains the optimal total
relaxation rate and thus preserves the asymptotic
maximum brightness.
For $\epsilon_0<\epsilon<2\epsilon_0$, the intrinsic
relaxation rate $\gamma_1$ alone exceeds this optimal
rate, reducing the maximum brightness.
For the two shelving processes, we obtain
\begin{equation}
	\frac{S_{\max,j}}{\kappa}\simeq
	\frac{r_j}{r_j+1}
	\left[\frac{\epsilon}{(r_j+1)F_j(T)}\right]^{1/r_j}
	\left(1-\frac{\epsilon_0}{\epsilon}\right)^{1+1/r_j},
	\label{eq:brightness_intrinsic}
\end{equation}
where $j=\mathrm{I,C}$ and $\epsilon>\epsilon_0$.

The analytical expressions recover the results of
Eq.~\eqref{eq:brightness_scaling} for
$\epsilon\gg\epsilon_0$ and account for the rapid
decrease in brightness as $\epsilon$ approaches
$\epsilon_0$.
Near $\epsilon_0$, the small remaining correlation
margin makes the maximum brightness sensitive to
corrections to the asymptotic correlations.
As shown by Eqs.~\eqref{eq:optimal_drive_intrinsic_D}
and \eqref{eq:optimal_drive_intrinsic}, the optimal
driving strength increases with $\epsilon$, reducing
the accuracy of the weak-driving approximation and
contributing to the deviations between the analytical
and numerical results at large $\epsilon$.
Nevertheless, at $\epsilon=10^{-5}$, coherent shelving
retains approximately $62\%$ of its maximum brightness
in the absence of intrinsic relaxation and yields
a maximum brightness approximately $63$ and $3.8$
times those of direct relaxation and incoherent
shelving, respectively. Taken together, Figs.~\ref{fig:4}(a) and \ref{fig:4}(b)
demonstrate that coherent shelving can substantially
improve the brightness--purity trade-off of continuous
single-photon sources even in the presence of intrinsic
emitter relaxation.

\section{Conclusion}\label{sec.6}

In conclusion, we have proposed a coherent shelving
scheme to improve the brightness--purity trade-off of
continuously driven single-photon sources based on
three-body interactions.
We have shown that premature recovery of the first
emitter reopens the photon-generating channel before
the cavity photon escapes, giving rise to multiphoton
emission.
Coherent coupling to an auxiliary state followed by
dissipative relaxation suppresses premature recovery
without increasing the mean recovery time.
In the absence of intrinsic relaxation, our analytical
and numerical results reveal distinct suppression
behaviors of multiphoton correlations for direct
relaxation, incoherent shelving, and coherent shelving,
with linear, quadratic, and cubic dependences on the
inverse mean recovery time in the weak-driving and
slow-recovery limits, respectively.
These behaviors lead to distinct scaling laws for the
maximum brightness in the high-purity limit,
$S_{\max}\propto\epsilon$, $\epsilon^{1/2}$, and
$\epsilon^{1/3}$, respectively.
Coherent shelving therefore allows faster recovery
and stronger driving under stringent constraints on
multiphoton correlations.

Furthermore, coherent shelving maintains a pronounced
brightness advantage over finite counting intervals
and reduces the brightness loss associated with
increasing the counting interval.
Intrinsic relaxation introduces an additional pathway
for premature recovery and limits the higher-order
suppression of multiphoton correlations.
Nevertheless, coherent shelving substantially improves
the brightness--purity trade-off even in the presence
of weak intrinsic emitter relaxation.
Our results identify the short-time recovery dynamics
of quantum emitters as an important degree of freedom
for controlling photon statistics and provide an
effective route toward high-purity and high-brightness
continuous single-photon sources in the weak-coupling
regime.

	\begin{acknowledgments}
		This work was supported by the Natural Science Foundation of Jilin Province under Grant No.~20240101013JC, the National Natural Science Foundation of China under Grants No.~62671543 and No.~12375020, the Talents Introduction Project of Anhui Science and Technology University under Grant Nos.~DQYJ202301 and DQYJ202006, the University-level Research Development Fund Project under Grant No.~FZ20250115, and the Scientific Research Foundation for Higher Education Institutions of Anhui Province under Grant No.~2024AH040057.
	\end{acknowledgments}

	\section*{Data availability}
	The data that support the findings of this study are available from the corresponding author upon reasonable request.

	\appendix

\section{Emitter Recovery Dynamics}\label{app:reset}

To derive the mean recovery time in Eq.~\eqref{eq:tau}, we consider the isolated recovery dynamics of the first emitter, initially prepared in $|e_1\rangle$, with $\gamma_1=0$.
Before the first relaxation event from $|f_1\rangle$ to $|g_1\rangle$, the unnormalized conditional state is $|\tilde{\psi}(t)\rangle=c_e(t)|e_1\rangle+c_f(t)|f_1\rangle$, where $c_e(t)$ and $c_f(t)$ are the unnormalized probability amplitudes associated with $|e_1\rangle$ and $|f_1\rangle$, respectively.
Their evolution is governed by
\begin{equation}
	\begin{aligned}
		\dot{c}_e(t)&=-ig_r c_f(t),\\
		\dot{c}_f(t)&=-ig_r c_e(t)-\frac{\gamma_s}{2}c_f(t),
	\end{aligned}
	\label{eq:reset_amplitudes}
\end{equation}
with the initial conditions $c_e(0)=1$ and $c_f(0)=0$.
The probability that no relaxation event has occurred by time $t$ is $\bar{P}(t)=|c_e(t)|^2+|c_f(t)|^2$, with the corresponding relaxation probability density $-\dot{\bar{P}}(t)=\gamma_s|c_f(t)|^2$.
The mean recovery time is therefore obtained as
\begin{equation}
	\tau=\int_0^\infty \bar{P}(t)\,dt
	=\frac{2}{\gamma_s}+\frac{\gamma_s}{4g_r^2},
\end{equation}
which reproduces Eq.~\eqref{eq:tau}.

\section{Weak-Driving Expansion}\label{app:B}

In this appendix, we consider the three reset processes
defined in Sec.~\ref{sec:reset} in the absence of intrinsic
relaxation, with $\gamma_1=1/\tau$ and $g_r=\gamma_s=0$
for direct relaxation, and $\gamma_1=0$ for both shelving
processes.
In the weak-driving limit, we expand the steady-state density
matrix in powers of the driving strength $\Omega$ as
\begin{equation}
	\rho_s=\sum_{k=0}^{\infty}\Omega^k\rho^{(k)},
\end{equation}
where $\rho^{(k)}$ is the coefficient of the $k$th-order
term in the expansion with respect to $\Omega$.
Substituting this expansion into Eq.~\eqref{eq:master}
under the steady-state condition $\dot{\rho}=0$ and
collecting terms of the same order in $\Omega$, we obtain
\begin{equation}
	\begin{aligned}
		0={}&-i\left[H_3+g_r\left(
		|f_1\rangle\langle e_1|+\mathrm{H.c.}
		\right),\rho^{(k)}\right]
		+\kappa\mathcal{D}[a]\rho^{(k)}\\
		&+\gamma_2\mathcal{D}[\sigma_2^-]\rho^{(k)}
		+\gamma_s\mathcal{D}[|g_1\rangle\langle f_1|]\rho^{(k)}
		+\gamma_1\mathcal{D}[|g_1\rangle\langle e_1|]\rho^{(k)}\\
		&+\delta_{j,\mathrm I}\gamma_s
		\mathcal{D}[|f_1\rangle\langle e_1|]\rho^{(k)}
		+[\sigma_2^+-\sigma_2^-,\rho^{(k-1)}],
	\end{aligned}
	\label{eq:weak_recursion}
\end{equation}
where $k\geq1$, and $\delta_{j,\mathrm I}$ equals unity
for incoherent shelving and zero otherwise.
The zeroth-order density matrix is
$\rho^{(0)}=|0,g_1,g_2\rangle\langle0,g_1,g_2|$,
with $\mathrm{Tr}[\rho^{(k)}]=0$ for $k\geq1$.
We solve these equations up to fourth order in $\Omega$
to obtain the steady-state photon statistics.

Let $p_j$ denote the steady-state population of the state
$|1,e_1,g_2\rangle$ for reset process $j$.
Solving Eq.~\eqref{eq:weak_recursion} up to second order
in $\Omega$, we obtain
\begin{equation}
	p_j\simeq
	\frac{16J^2\Omega^2}
	{(4J^2+\kappa\gamma_2K_j)^2},
	\label{eq:single_photon_population}
\end{equation}
where $K_{\mathrm D}=1+1/(\kappa\tau)$,
$K_{\mathrm I}=1+2/(\kappa\tau)$, and
$K_{\mathrm C}=1+9/[\kappa\tau(\kappa\tau+3)]$.
Including the populations of the other single-photon
states, we obtain the mean photon number
\begin{equation}
	\langle a^\dagger a\rangle_j
	\simeq K_jp_j
	=\frac{16J^2\Omega^2K_j}
	{(4J^2+\kappa\gamma_2K_j)^2}.
	\label{eq:mean_photon_analytical}
\end{equation}
In the limit $\kappa\tau\gg1$, we have $K_j\simeq1$,
yielding the same mean photon number for all three
reset processes.

In the basis
$\{|1,g_1,g_2\rangle,|1,g_1,e_2\rangle\}$,
we denote the feeding contribution of the recovery
jumps to the density-matrix equation by
$\left.\dot{\rho}\right|_{\mathrm{res}}$.
This contribution originates from the $|e_1\rangle$
manifold for direct relaxation and from the
$|f_1\rangle$ manifold for both shelving processes.
In the weak-driving limit, we obtain
\begin{equation}
	\left.\dot{\rho}\right|_{\mathrm{res}}
	\simeq p_j
	\begin{pmatrix}
		R_{0j} & \Omega R_{1j}\\
		\Omega R_{1j} & \Omega^2R_{2j}
	\end{pmatrix},
\end{equation}
where $R_{0j}$, $R_{1j}$, and $R_{2j}$ are the
reset-induced feeding coefficients, with the first
subscript indicating the additional power of $\Omega$
relative to $p_j$. Specifically, we obtain
\begin{equation}
	R_{0j}=
	\frac{\kappa[\gamma_1+\gamma_s(K_j-1)]}
	{\kappa+\gamma_s},
\end{equation}
and
\begin{equation}
	\frac{R_{1j}}{R_{0j}}=
	\begin{cases}
		\dfrac{2}{\kappa+\gamma_1+\gamma_2},
		& j=\mathrm{D},\\[8pt]
		\dfrac{2[3(\kappa+\gamma_s)+\gamma_2]}
		{(\kappa+\gamma_s+\gamma_2)
			(2\kappa+2\gamma_s+\gamma_2)},
		& j=\mathrm{I},\\[8pt]
		\dfrac{2(2\kappa+\gamma_2+\gamma_s)}
		{(\kappa+\gamma_2)(\kappa+\gamma_2+\gamma_s)
			+4g_r^2},
		& j=\mathrm{C}.
	\end{cases}
\end{equation}
The corresponding expressions for $R_{2j}$ are
\begin{equation}
	R_{2j}=
	\begin{cases}
		\dfrac{R_{1j}^2}{R_{0j}},
		& j=\mathrm{D,C},\\[8pt]
		\dfrac{2R_{1j}
			+4\gamma_s^2/(\kappa+\gamma_s+\gamma_2)^2}
		{\kappa+\gamma_s+\gamma_2},
		& j=\mathrm{I}.
	\end{cases}
\end{equation}

The generation of a second photon is governed by the
coherence between $|1,g_1,e_2\rangle$ and $|2,e_1,g_2\rangle$.
From the steady-state balance between the three-body
interaction and cavity decay, we obtain
\begin{equation}
	\langle a^{\dagger 2}a^2\rangle_j
	\simeq\frac{2\sqrt{2}J}{\kappa}
	\mathrm{Im}\langle1,g_1,e_2|\rho_s|2,e_1,g_2\rangle.
\end{equation}
Solving the third- and fourth-order equations in
Eq.~\eqref{eq:weak_recursion} and using
Eq.~\eqref{eq:mean_photon_analytical}, we obtain
\begin{equation}
	\begin{aligned}
		g_j^{(2)}(0)\simeq{}&
		\frac{(4J^2+\kappa\gamma_2K_j)^2}
		{4\kappa K_j^2D_j}\\
		&\times\left[
		\frac{R_{2j}}{\kappa+\gamma_2}
		+\frac{(R_{0j}/\kappa+R_{1j})W_j}
		{(\kappa+\gamma_2/2)L_j+2J^2}
		\right],
	\end{aligned}
	\label{eq:g2_full_weak}
\end{equation}
where $L_j=(3\kappa+\gamma_1+\delta_{j,\mathrm I}\gamma_s)/2
+2g_r^2/(3\kappa+\gamma_s)$.
The remaining coefficients are given by
\begin{equation}
	\begin{aligned}
		U_j={}&
		\frac{
			4J^2g_r\left(
			\dfrac{1}{2\kappa+\gamma_1+\delta_{j,\mathrm I}\gamma_s}
			+\dfrac{1}{3\kappa+\gamma_2+\gamma_s}
			\right)}
		{\dfrac{4\kappa+\gamma_1+(1+\delta_{j,\mathrm I})\gamma_s}{2}
			+2g_r^2\left(
			\dfrac{1}{2\kappa+\gamma_1+\delta_{j,\mathrm I}\gamma_s}
			+\dfrac{1}{2\kappa+\gamma_s}
			\right)
			+\dfrac{4J^2}{3\kappa+\gamma_2+\gamma_s}},\\[6pt]
		D_j={}&
		\frac{3\kappa+\gamma_2+\gamma_1
			+\delta_{j,\mathrm I}\gamma_s}{2}
		+4J^2\left(
		\frac{1}{\kappa+\gamma_2}
		+\frac{1}{2\kappa+\gamma_1+\delta_{j,\mathrm I}\gamma_s}
		\right)\\
		&+\frac{2g_r(g_r-U_j)}
		{3\kappa+\gamma_2+\gamma_s}
		-\frac{2g_rU_j}
		{2\kappa+\gamma_1+\delta_{j,\mathrm I}\gamma_s},\\[6pt]
		W_j={}&1+\frac{2L_j}{\kappa+\gamma_2}
		-\frac{4g_r(g_r-U_j)}
		{(3\kappa+\gamma_2+\gamma_s)(3\kappa+\gamma_s)}.
	\end{aligned}
\end{equation}
Equation~\eqref{eq:g2_full_weak} retains the full dependence
on $\kappa\tau$. In the limit $\kappa\tau\gg1$, we have
$K_j\simeq1$ and $R_{0j}\simeq d_j\kappa/(\kappa\tau)^{r_j}$,
where $(r_{\mathrm D},r_{\mathrm I},r_{\mathrm C})=(1,2,3)$ and
$(d_{\mathrm D},d_{\mathrm I},d_{\mathrm C})=(1,4,27)$.
We define the limiting feeding coefficients as
$h_{mj}=\lim_{\kappa\tau\to\infty}(R_{mj}/R_{0j})$
for $m=1,2$.
The remaining coefficients approach the common values
$L_0=3\kappa/2$,
$D_0=(3\kappa+\gamma_2)/2
+4J^2/(\kappa+\gamma_2)+2J^2/\kappa$, and
$W_0=1+3\kappa/(\kappa+\gamma_2)$.
Equation~\eqref{eq:g2_full_weak} then reduces to
Eq.~\eqref{eq:g2_reset_scaling}, with
\begin{equation}
	C_j=\frac{d_j(4J^2+\kappa\gamma_2)^2}{4D_0}
	\left[
	\frac{h_{2j}}{\kappa+\gamma_2}
	+\frac{(1/\kappa+h_{1j})W_0}
	{(\kappa+\gamma_2/2)L_0+2J^2}
	\right].
\end{equation}
\section{Finite-Window Correlations and Maximum Brightness}
\label{app:C}

Using the same reset parameters as in Appendix~\ref{app:B},
we consider the joint limit $\Omega/\kappa\to0$ and
$\kappa\tau\to\infty$, with $J/\kappa$, $\gamma_2/\kappa$,
$\kappa T$, and $\Omega^2\tau/\kappa$ held fixed.
Let $P_g$ denote the total steady-state population
of the ground state $|g_1\rangle$ of the first emitter.
In this limit, the single-photon response obtained in
Eq.~\eqref{eq:single_photon_population} is weighted by
$P_g$, yielding
$p_j\simeq16J^2\Omega^2P_g/(4J^2+\kappa\gamma_2)^2$.
Since $K_j\simeq1$, the photon emission rate is given by
$S\simeq\kappa p_j=S_0P_g$, where
$S_0=16\kappa J^2\Omega^2/(4J^2+\kappa\gamma_2)^2$
denotes the emission rate for unit population of
$|g_1\rangle$ within this approximation.
In the slow-recovery limit, the steady-state population
outside $|g_1\rangle$ satisfies $1-P_g\simeq S\tau$.
Combining these relations, we obtain
\begin{equation}
	S\simeq\frac{S_0}{1+S_0\tau}.
	\label{eq:brightness_asymptotic}
\end{equation}

For a given counting interval $T$, we apply the quantum
regression theorem to the unnormalized conditional state
$a\rho_s a^\dagger$.
Taking into account both the two-photon occupation
before the first detection and the subsequent photon
generation, we obtain
$\langle N_T(N_T-1)\rangle
\simeq P_g(S_0T)^2F_j(T)/(\kappa\tau)^{r_j}$,
where the suppression orders obtained from the
conditional evolution are $r_{\mathrm D}=1$,
$r_{\mathrm I}=2$, and $r_{\mathrm C}=3$,
and $F_j(T)$ is a dimensionless function determined
by $J$, $\kappa$, $\gamma_2$, and $T$.
Using $\langle N_T\rangle=ST$, $S\simeq S_0P_g$,
and $P_g\simeq1-S\tau$, we obtain
\begin{equation}
	g_{\mathrm{bin},j}^{(2)}(T)
	\simeq
	\frac{F_j(T)}
	{(\kappa\tau)^{r_j}(1-S\tau)}.
	\label{eq:g2bin_asymptotic}
\end{equation}

To evaluate $F_j(T)$, we consider the unnormalized
conditional state $\rho_{\mathrm c}(t)$ with the
initial condition $\rho_{\mathrm c}(0)=a\rho_s a^\dagger$.
Let $\widetilde{\rho}_{\mathrm c}(z)$ denote its
Laplace transform, where $z$ is the Laplace variable.
Applying the Laplace transform to the master equation
for each reset process, we obtain
\begin{equation}
	\begin{aligned}
		z\widetilde{\rho}_{\mathrm c}(z)-a\rho_s a^\dagger
		={}&-i[H_{\mathrm{tot}},\widetilde{\rho}_{\mathrm c}(z)]
		+\kappa\mathcal{D}[a]\widetilde{\rho}_{\mathrm c}(z)\\
		&+\gamma_2\mathcal{D}[\sigma_2^-]\widetilde{\rho}_{\mathrm c}(z)
		+\gamma_s\mathcal{D}[|g_1\rangle\langle f_1|]
		\widetilde{\rho}_{\mathrm c}(z)\\
		&+\gamma_1\mathcal{D}[|g_1\rangle\langle e_1|]
		\widetilde{\rho}_{\mathrm c}(z)
		+\delta_{j,\mathrm I}\gamma_s
		\mathcal{D}[|f_1\rangle\langle e_1|]
		\widetilde{\rho}_{\mathrm c}(z).
	\end{aligned}
	\label{eq:laplace_regression}
\end{equation}
Using $g^{(2)}(t)=\kappa^2\mathrm{Tr}
[a^\dagger a\rho_{\mathrm c}(t)]/S^2$
and Eq.~\eqref{eq:g2bin_asymptotic},
we obtain
\begin{equation}
	F_j(T)\simeq
	\frac{2\kappa^2(\kappa\tau)^{r_j}P_g}{S^2T^2}
	\int_0^T(T-t)
	\mathrm{Tr}[a^\dagger a\rho_{\mathrm c}(t)]\,dt.
\end{equation}
Solving Eq.~\eqref{eq:laplace_regression} and performing
the inverse Laplace transform, we obtain
\begin{equation}
	\begin{aligned}
		F_j(T)={}&
		\frac{d_j\kappa(4J^2+\kappa\gamma_2)^2}{4T^2}
		\sum_{\lambda}
		\frac{1}{\displaystyle\prod_{\mu\ne\lambda}(\mu-\lambda)}
		\Bigg\{
		M_{\lambda j}\mathcal{B}_1(\lambda,T)
		+\frac{A_\lambda}{\kappa}\mathcal{E}_1(0)\\
		&+\sum_{n=1}^{r_j}\Bigg[
		G_{nj}\left(
		A_\lambda\mathcal{E}_{n+1}(0)
		+\frac{4Q_\lambda+2\gamma_2A_\lambda}{\gamma_2^2}
		\mathcal{E}_n(0)
		\right)\\
		&\qquad+
		H_{nj}\left(\frac{4Q_\lambda}{\gamma_2}+A_\lambda\right)
		\mathcal{E}_n(\gamma_2/2)
		+I_{nj}Q_\lambda\mathcal{E}_n(\gamma_2)
		\Bigg]\Bigg\},
	\end{aligned}
	\label{eq:finite_window_analytic}
\end{equation}
where the coefficients $d_j$ are defined in Appendix~\ref{app:B}.
The indices $\lambda$ and $\mu$ run over
$\lambda_\pm$, $2\lambda_\pm$, and $\lambda_++\lambda_-$,
with $\lambda_\pm=[\kappa+\gamma_2
\pm\sqrt{(\kappa-\gamma_2)^2-16J^2}]/4$.
Coincident poles are treated by taking the corresponding limits.
Here, $A_\lambda=\kappa+\gamma_2-3\lambda$ and
$Q_\lambda=(\gamma_2/2-\lambda)(\kappa/2-\lambda)+J^2$.
For each $\lambda$ and $T$, the functions
$\mathcal{B}_n$ and $\mathcal{E}_n$ are given by
\begin{equation*}
	\begin{aligned}
		\mathcal{B}_n(\beta,T)
		&=
		\frac{\beta T-n+
			e^{-\beta T}\displaystyle\sum_{m=0}^{n-1}
			(n-m)(\beta T)^m/m!}{\beta^{n+1}},\\
		\mathcal{E}_n(\beta)
		&=
		\frac{\mathcal{B}_1(\lambda,T)
			-\displaystyle\sum_{m=1}^{n}
			(\beta-\lambda)^{m-1}\mathcal{B}_m(\beta,T)}
		{(\beta-\lambda)^n},
	\end{aligned}
\end{equation*}
with $\mathcal{B}_n(0,T)=T^{n+1}/(n+1)!$
and $\mathcal{E}_n(\lambda)=\mathcal{B}_{n+1}(\lambda,T)$.
Using the limiting feeding coefficients defined in
Appendix~\ref{app:B}, we introduce
$\tilde{h}_j=h_{1j}-2/\gamma_2$.
The coefficients $G_{nj}$, $H_{nj}$, and $I_{nj}$
for $n=1,\ldots,r_j$ are given by
\begin{equation}
	(G_{nj},H_{nj},I_{nj})
	=\frac{\kappa^{n-1}}{(n-1)!}
	\times
	\begin{cases}
		\left(1,\tilde{h}_j,\tilde{h}_j^2+h_{2j}-h_{1j}^2\right),
		& n=1,\\[4pt]
		\left(1,\tilde{h}_{\mathrm D},\tilde{h}_{\mathrm D}^2\right),
		& n=r_j>1,\\[4pt]
		\left(1,\dfrac{\tilde{h}_j+\tilde{h}_{\mathrm D}}{2},
		\tilde{h}_j\tilde{h}_{\mathrm D}\right),
		& 1<n<r_j.
	\end{cases}
\end{equation}
The contribution from the initial conditional state
is given by
\begin{equation}
	\begin{aligned}
		M_{\lambda j}={}&Q_\lambda\left\{
		\frac{V_j}{\kappa}
		\left[(\gamma_2-\lambda)
		\left(\frac{\gamma_2+3\kappa}{2}-\lambda\right)
		+2J^2\right]
		+\frac{2X_j+h_{2j}-2J^2V_j}{\kappa+\gamma_2}
		\right\}\\
		&+X_j\left\{
		A_\lambda+\frac{4}{3\kappa}
		\left[(\gamma_2-\lambda)(\gamma_2/2-\lambda)-2J^2\right]
		\right\},
	\end{aligned}
\end{equation}
with $X_j=(1/\kappa+h_{1j})/
[\kappa+\gamma_2/2+4J^2/(3\kappa)]$ and
\begin{equation}
	V_j=\frac{1}{D_0}
	\left[
	\frac{4X_j}{3\kappa}
	+\frac{2(2X_j+h_{2j})}{\kappa+\gamma_2}
	\right].
\end{equation}
In the limit $T\to0$, we recover $F_j(0)=C_j$.

Under the constraint $g_{\mathrm{bin},j}^{(2)}(T)\leq\epsilon$,
the maximum emission rate within the joint approximation
is attained at $g_{\mathrm{bin},j}^{(2)}(T)\simeq\epsilon$.
From Eq.~\eqref{eq:g2bin_asymptotic}, we obtain
\begin{equation}
	\left(\frac{S}{\kappa}\right)^{r_j}
	\simeq
	\frac{\epsilon}{F_j(T)}
	(S\tau)^{r_j}(1-S\tau).
\end{equation}
Maximizing the right-hand side with respect to $S\tau$
yields $S_{\max,j}\tau\simeq r_j/(r_j+1)$
at the optimum. The maximum emission rate is then given by
\begin{equation}
	\frac{S_{\max,j}}{\kappa}
	\simeq
	\frac{r_j}{r_j+1}
	\left[\frac{\epsilon}{(r_j+1)F_j(T)}\right]^{1/r_j},
	\label{eq:brightness_max_analytical}
\end{equation}
which reduces to Eq.~\eqref{eq:brightness_scaling}
for $r_j=1,2,3$. At the optimum, Eq.~\eqref{eq:brightness_asymptotic}
gives $S_0\simeq(r_j+1)S_{\max,j}$.
The corresponding optimal recovery time $\tau_{\mathrm{opt},j}$
and driving strength $\Omega_{\mathrm{opt},j}$ are given by
\begin{equation}
	\begin{aligned}
		\kappa\tau_{\mathrm{opt},j}
		&\simeq
		\left[
		\frac{(r_j+1)F_j(T)}{\epsilon}
		\right]^{1/r_j},\\[4pt]
		\frac{\Omega_{\mathrm{opt},j}}{\kappa}
		&\simeq
		\frac{4J^2+\kappa\gamma_2}{4\kappa J}
		\sqrt{r_j}
		\left[
		\frac{\epsilon}{(r_j+1)F_j(T)}
		\right]^{1/(2r_j)}.
	\end{aligned}
	\label{eq:optimal_parameters}
\end{equation}
\section{Asymptotic Results with Intrinsic Emitter Relaxation}
\label{app:D}

For direct relaxation, the mean recovery time in the
presence of intrinsic relaxation becomes
$(1/\tau+\gamma_1)^{-1}$.
Applying the joint approximation of Appendix~\ref{app:C}
with this recovery time in place of $\tau$ in
Eqs.~\eqref{eq:brightness_asymptotic} and
\eqref{eq:g2bin_asymptotic} yields the expression for
$g_{\mathrm{bin,D}}^{(2)}(T)$ in
Eq.~\eqref{eq:g2bin_intrinsic}.
For the two shelving processes, we adopt the joint
approximation of Appendix~\ref{app:C} with
$\gamma_1\tau\ll1$.
Within this approximation, a single intrinsic relaxation
jump from $|e_1\rangle$ to $|g_1\rangle$ produces the same
conditional photon-generation dynamics as direct
relaxation.
The corresponding contribution to the factorial moment
is obtained by replacing $1/\tau$ with $\gamma_1$
in the direct-relaxation contribution.
Combining the contributions from engineered recovery
and intrinsic relaxation, we obtain
\begin{equation}
	\langle N_T(N_T-1)\rangle_j
	\simeq P_g(S_0T)^2
	\left[
	\frac{F_j(T)}{(\kappa\tau)^{r_j}}
	+\frac{\gamma_1}{\kappa}F_{\mathrm D}(T)
	\right],
	\label{eq:factorial_intrinsic}
\end{equation}
where $j=\mathrm{I,C}$.
For $\gamma_1\tau\ll1$, the relations $S\simeq S_0P_g$
and $P_g\simeq1-S\tau$ remain valid.
Dividing Eq.~\eqref{eq:factorial_intrinsic} by
$(ST)^2$ and using Eq.~\eqref{eq:brightness_asymptotic}
yields the remaining two expressions in
Eq.~\eqref{eq:g2bin_intrinsic}.

For direct relaxation, we denote the total relaxation
rate by $\Gamma_{\mathrm D}=1/\tau+\gamma_1$.
Replacing $\tau$ with $1/\Gamma_{\mathrm D}$ in
Eq.~\eqref{eq:g2bin_asymptotic} and setting
$g_{\mathrm{bin,D}}^{(2)}(T)\simeq\epsilon$, we obtain
\begin{equation}
	\frac{S}{\kappa}\simeq
	\frac{\Gamma_{\mathrm D}}{\kappa}
	\left[
	1-\frac{F_{\mathrm D}(T)\Gamma_{\mathrm D}}
	{\epsilon\kappa}
	\right].
	\label{eq:brightness_intrinsic_direct}
\end{equation}
Defining $\epsilon_0=F_{\mathrm D}(T)\gamma_1/\kappa$,
we obtain the optimal total relaxation rate that
maximizes $S$ under the condition
$\Gamma_{\mathrm D}\geq\gamma_1$ as
$\Gamma_{\mathrm D}^{\mathrm{opt}}\simeq
\epsilon\kappa/[2F_{\mathrm D}(T)]$
for $\epsilon\geq2\epsilon_0$ and
$\Gamma_{\mathrm D}^{\mathrm{opt}}=\gamma_1$
for $\epsilon_0<\epsilon<2\epsilon_0$.
The latter corresponds to the limit $1/\tau\to0$.
Substituting $\Gamma_{\mathrm D}^{\mathrm{opt}}$ into
Eq.~\eqref{eq:brightness_intrinsic_direct}, we obtain
\begin{equation}
	\frac{S_{\max,\mathrm D}}{\kappa}\simeq
	\begin{cases}
		\dfrac{\epsilon}{4F_{\mathrm D}(T)},
		& \epsilon\geq2\epsilon_0,\\[8pt]
		\dfrac{\gamma_1}{\kappa}
		\left(1-\dfrac{\epsilon_0}{\epsilon}\right),
		& \epsilon_0<\epsilon<2\epsilon_0,
	\end{cases}
\end{equation}
which reproduces Eq.~\eqref{eq:brightness_intrinsic_D}.
The corresponding optimal recovery time is obtained
from $1/\tau_{\mathrm{opt,D}}=
\Gamma_{\mathrm D}^{\mathrm{opt}}-\gamma_1$, giving
\begin{equation}
	\kappa\tau_{\mathrm{opt,D}}\simeq
	\begin{cases}
		\dfrac{2F_{\mathrm D}(T)}{\epsilon-2\epsilon_0},
		& \epsilon>2\epsilon_0,\\[8pt]
		\infty,
		& \epsilon_0<\epsilon\leq2\epsilon_0.
	\end{cases}
	\label{eq:optimal_recovery_intrinsic_D}
\end{equation}
The limit $\tau_{\mathrm{opt,D}}\to\infty$ corresponds
to recovery solely through intrinsic relaxation.
Replacing $\tau$ with $1/\Gamma_{\mathrm D}^{\mathrm{opt}}$
in Eq.~\eqref{eq:brightness_asymptotic} and setting
$S=S_{\max,\mathrm D}$, we obtain the optimal driving
strength
\begin{equation}
	\frac{\Omega_{\mathrm{opt,D}}}{\kappa}
	\simeq
	\frac{4J^2+\kappa\gamma_2}{4\kappa J}
	\begin{cases}
		\displaystyle
		\sqrt{\frac{\epsilon}{2F_{\mathrm D}(T)}},
		& \epsilon\geq2\epsilon_0,\\[8pt]
		\displaystyle
		\sqrt{\frac{\epsilon-\epsilon_0}{F_{\mathrm D}(T)}},
		& \epsilon_0<\epsilon<2\epsilon_0.
	\end{cases}
	\label{eq:optimal_drive_intrinsic_D}
\end{equation}

For the two shelving processes, combining
Eqs.~\eqref{eq:g2bin_intrinsic} and
\eqref{eq:brightness_asymptotic} and setting
$g_{\mathrm{bin},j}^{(2)}(T)\simeq\epsilon$, we obtain
\begin{equation}
	\frac{S}{\kappa}\simeq
	\frac{1}{\kappa\tau}
	\left(1-\frac{\epsilon_0}{\epsilon}\right)
	-\frac{F_j(T)}{\epsilon(\kappa\tau)^{r_j+1}}.
	\label{eq:brightness_intrinsic_shelving}
\end{equation}
To maximize $S$ for $\epsilon>\epsilon_0$, we obtain
the optimal recovery time
\begin{equation}
	\kappa\tau_{\mathrm{opt},j}\simeq
	\left[
	\frac{(r_j+1)F_j(T)}{\epsilon-\epsilon_0}
	\right]^{1/r_j}.
	\label{eq:optimal_recovery_intrinsic}
\end{equation}
Substituting $\tau_{\mathrm{opt},j}$ into
Eq.~\eqref{eq:brightness_intrinsic_shelving}, we obtain
\begin{equation}
	\frac{S_{\max,j}}{\kappa}\simeq
	\frac{r_j}{r_j+1}
	\left[\frac{\epsilon}{(r_j+1)F_j(T)}\right]^{1/r_j}
	\left(1-\frac{\epsilon_0}{\epsilon}\right)^{1+1/r_j},
\end{equation}
where $j=\mathrm{I,C}$, which reproduces
Eq.~\eqref{eq:brightness_intrinsic}.
At the optimum, Eq.~\eqref{eq:brightness_asymptotic}
gives $S_0\tau_{\mathrm{opt},j}\simeq
r_j(\epsilon-\epsilon_0)/(\epsilon+r_j\epsilon_0)$.
Using Eq.~\eqref{eq:optimal_recovery_intrinsic}
and the expression for $S_0$, we obtain the optimal
driving strength
\begin{equation}
	\frac{\Omega_{\mathrm{opt},j}}{\kappa}
	\simeq
	\frac{4J^2+\kappa\gamma_2}{4\kappa J}
	\sqrt{\frac{r_j(\epsilon-\epsilon_0)}
		{\epsilon+r_j\epsilon_0}}
	\left[
	\frac{\epsilon-\epsilon_0}
	{(r_j+1)F_j(T)}
	\right]^{1/(2r_j)}.
	\label{eq:optimal_drive_intrinsic}
\end{equation}
In the limit $\gamma_1\to0$, the optimal recovery
times and driving strengths for all three reset
processes reduce to those given in
Eq.~\eqref{eq:optimal_parameters}.


\begin{thebibliography}{99}

\bibitem{2023NRP326}
C.~Couteau, S.~Barz, T.~Durt, T.~Gerrits, J.~Huwer,
R.~Prevedel, J.~Rarity, A.~Shields, and G.~Weihs,
Applications of single photons to quantum communication and computing,
\href{https://doi.org/10.1038/s42254-023-00583-2}
{Nat.\ Rev.\ Phys.\ \textbf{5}, 326 (2023)}.

\bibitem{2025PRL210801}
Y.~Zhang, X.~Ding, Y.~Li, L.~Zhang, Y.-P.~Guo,
G.-Q.~Wang, Z.~Ning, M.-C.~Xu, R.-Z.~Liu, J.-Y.~Zhao,
G.-Y.~Zou, H.~Wang, Y.~Cao, Y.-M.~He, C.-Z.~Peng,
Y.-H.~Huo, S.-K.~Liao, C.-Y.~Lu, F.~Xu, and J.-W.~Pan,
Experimental single-photon quantum key distribution surpassing
the fundamental weak coherent-state rate limit,
\href{https://doi.org/10.1103/PhysRevLett.134.210801}
{Phys.\ Rev.\ Lett.\ \textbf{134}, 210801 (2025)}.

\bibitem{2024LSA150}
J.~Yang, Z.~Jiang, F.~Benthin, J.~Hanel, T.~Fandrich,
R.~Joos, S.~Bauer, S.~Kolatschek, A.~Hreibi,
E.~P.~Rugeramigabo, M.~Jetter, S.~L.~Portalupi,
M.~Zopf, P.~Michler, S.~K\"uck, and F.~Ding,
High-rate intercity quantum key distribution with a
semiconductor single-photon source,
\href{https://doi.org/10.1038/s41377-024-01488-0}
{Light Sci.\ Appl.\ \textbf{13}, 150 (2024)}.

\bibitem{2025NP387}
X.~Ding, Y.-P.~Guo, M.-C.~Xu, R.-Z.~Liu, G.-Y.~Zou,
J.-Y.~Zhao, Z.-X.~Ge, Q.-H.~Zhang, H.-L.~Liu,
L.-J.~Wang, M.-C.~Chen, H.~Wang, Y.-M.~He,
Y.-H.~Huo, C.-Y.~Lu, and J.-W.~Pan,
High-efficiency single-photon source above the loss-tolerant
threshold for efficient linear optical quantum computing,
\href{https://doi.org/10.1038/s41566-025-01639-8}
{Nat.\ Photonics \textbf{19}, 387 (2025)}.

\bibitem{2026NCWcenter}
B.~Lefaucher, Y.~Baron, J.-B.~Jager, V.~Calvo,
C.~Els\"asser, G.~Coppola, F.~Mazen, S.~Kerdil\`es,
F.~Cache, A.~Dr\'eau, and J.-M.~G\'erard,
Bright and pure single-photon source in silicon by nanoscale
positioning of a color center in a microcavity,
\href{https://doi.org/10.1038/s41467-026-78809-x}
{Nat.\ Commun.\ \textbf{17}, 12034 (2026)}.

\bibitem{2021npjQI140}
Y.~Lu, A.~Bengtsson, J.~J.~Burnett, B.~Suri,
S.~R.~Sathyamoorthy, H.~Renberg Nilsson, M.~Scigliuzzo,
J.~Bylander, G.~Johansson, and P.~Delsing,
Quantum efficiency, purity and stability of a tunable,
narrowband microwave single-photon source,
\href{https://doi.org/10.1038/s41534-021-00480-5}
{npj Quantum Inf.\ \textbf{7}, 140 (2021)}.

\bibitem{2019PRX021016}
A.~Grimm, F.~Blanchet, R.~Albert, J.~Lepp\"akangas,
S.~Jebari, D.~Hazra, F.~Gustavo, J.-L.~Thomassin,
E.~Dupont-Ferrier, F.~Portier, and M.~Hofheinz,
Bright on-demand source of antibunched microwave photons
based on inelastic Cooper pair tunneling,
\href{https://doi.org/10.1103/PhysRevX.9.021016}
{Phys.\ Rev.\ X\ \textbf{9}, 021016 (2019)}.

\bibitem{2024PRB014109}
Y.~Guo, J.~P.~Hadden, R.~N.~Clark, S.~G.~Bishop,
and A.~J.~Bennett,
Emission dynamics of optically driven aluminum nitride
quantum emitters,
\href{https://doi.org/10.1103/PhysRevB.110.014109}
{Phys.\ Rev.\ B\ \textbf{110}, 014109 (2024)}.

\bibitem{2024SR2684}
S.~Khalid and F.~P.~Laussy,
Perfect single-photon sources,
\href{https://doi.org/10.1038/s41598-023-47585-9}
{Sci.\ Rep.\ \textbf{14}, 2684 (2024)}.

\bibitem{1997PRL1467}
A.~Imamo{\u{g}}lu, H.~Schmidt, G.~Woods, and M.~Deutsch,
Strongly interacting photons in a nonlinear cavity,
\href{https://doi.org/10.1103/PhysRevLett.79.1467}
{Phys.\ Rev.\ Lett.\ \textbf{79}, 1467 (1997)}.

\bibitem{2020LPR1900279}
E.~Zubizarreta Casalengua, J.~C.~L\'opez Carre\~no,
F.~P.~Laussy, and E.~del Valle,
Conventional and unconventional photon statistics,
\href{https://doi.org/10.1002/lpor.201900279}
{Laser Photon.\ Rev.\ \textbf{14}, 1900279 (2020)}.

\bibitem{2005Nature87}
K.~M.~Birnbaum, A.~Boca, R.~Miller, A.~D.~Boozer,
T.~E.~Northup, and H.~J.~Kimble,
Photon blockade in an optical cavity with one trapped atom,
\href{https://doi.org/10.1038/nature03804}
{Nature \textbf{436}, 87 (2005)}.

\bibitem{2008NP859}
A.~Faraon, I.~Fushman, D.~Englund, N.~Stoltz,
P.~Petroff, and J.~Vu\v{c}kovi\'c,
Coherent generation of non-classical light on a chip
via photon-induced tunnelling and blockade,
\href{https://doi.org/10.1038/nphys1078}
{Nat.\ Phys.\ \textbf{4}, 859 (2008)}.

\bibitem{2011PRL243601}
C.~Lang, D.~Bozyigit, C.~Eichler, L.~Steffen,
J.~M.~Fink, A.~A.~Abdumalikov, Jr., M.~Baur,
S.~Filipp, M.~P.~da Silva, A.~Blais, and A.~Wallraff,
Observation of resonant photon blockade at microwave
frequencies using correlation function measurements,
\href{https://doi.org/10.1103/PhysRevLett.106.243601}
{Phys.\ Rev.\ Lett.\ \textbf{106}, 243601 (2011)}.

\bibitem{2010PRL183601}
T.~C.~H.~Liew and V.~Savona,
Single photons from coupled quantum modes,
\href{https://doi.org/10.1103/PhysRevLett.104.183601}
{Phys.\ Rev.\ Lett.\ \textbf{104}, 183601 (2010)}.

\bibitem{2011PRA021802}
M.~Bamba, A.~Imamo{\u{g}}lu, I.~Carusotto, and C.~Ciuti,
Origin of strong photon antibunching in weakly nonlinear
photonic molecules,
\href{https://doi.org/10.1103/PhysRevA.83.021802}
{Phys.\ Rev.\ A \textbf{83}, 021802(R) (2011)}.

\bibitem{2017PRA053810}
H.~Flayac and V.~Savona,
Unconventional photon blockade,
\href{https://doi.org/10.1103/PhysRevA.96.053810}
{Phys.\ Rev.\ A \textbf{96}, 053810 (2017)}.

\bibitem{2018PRL043601}
H.~J.~Snijders, J.~A.~Frey, J.~Norman, H.~Flayac,
V.~Savona, A.~C.~Gossard, J.~E.~Bowers, M.~P.~van Exter,
D.~Bouwmeester, and W.~L\"offler,
Observation of the unconventional photon blockade,
\href{https://doi.org/10.1103/PhysRevLett.121.043601}
{Phys.\ Rev.\ Lett.\ \textbf{121}, 043601 (2018)}.

\bibitem{2018PRL043602}
C.~Vaneph, A.~Morvan, G.~Aiello, M.~F\'echant,
M.~Aprili, J.~Gabelli, and J.~Est\`eve,
Observation of the unconventional photon blockade
in the microwave domain,
\href{https://doi.org/10.1103/PhysRevLett.121.043602}
{Phys.\ Rev.\ Lett.\ \textbf{121}, 043602 (2018)}.

\bibitem{2025PRA043714}
S.-X.~Wu, X.-C.~Gao, H.-H.~Cheng, and C.-H.~Bai,
Nonreciprocal photon blockade induced by parametric
amplification in an asymmetrical cavity,
\href{https://doi.org/10.1103/PhysRevA.111.043714}
{Phys.\ Rev.\ A \textbf{111}, 043714 (2025)}.

\bibitem{2026PRA013724}
M.~M.~Mahana, S.~Das, and T.~N.~Dey,
Unconventional photon blockade in cavity QED
with parametric amplification,
\href{https://doi.org/10.1103/twhg-9tks}
{Phys.\ Rev.\ A \textbf{113}, 013724 (2026)}.

\bibitem{2015SR11223}
H.~Flayac, D.~Gerace, and V.~Savona,
An all-silicon single-photon source by
unconventional photon blockade,
\href{https://doi.org/10.1038/srep11223}
{Sci.\ Rep.\ \textbf{5}, 11223 (2015)}.

\bibitem{2025PRL183601}
Y.-H.~Zhou, T.~Liu, Q.-P.~Su, X.-Y.~Zhang,
Q.-C.~Wu, D.-X.~Chen, Z.-C.~Shi, H.~Z.~Shen,
and C.-P.~Yang,
Universal photon blockade,
\href{https://doi.org/10.1103/PhysRevLett.134.183601}
{Phys.\ Rev.\ Lett.\ \textbf{134}, 183601 (2025)}.

\bibitem{2026npjQI162}
Y.~Wang, X.~Zheng, T.~C.~H.~Liew, and Y.~D.~Chong,
Long-lived photon blockade with weak optical nonlinearity,
\href{https://doi.org/10.1038/s41534-026-01293-0}
{npj Quantum Inf.\ \textbf{12}, 162 (2026)}.

\bibitem{2026PRA013733}
C.~McCollum and I.~M.~Mirza,
Exploring photon blockade in multimode Jaynes-Cummings
models with two-photon dissipation,
\href{https://doi.org/10.1103/bns1-75kg}
{Phys.\ Rev.\ A \textbf{113}, 013733 (2026)}.

\bibitem{2024OE17793}
Y.~You, L.~Feng, B.~Chen, D.~Chen, Y.~Peng, and S.~Gong,
Photon blockade with high photon occupation via
cavity electromagnetically induced transparency,
\href{https://doi.org/10.1364/OE.519368}
{Opt.\ Express \textbf{32}, 17793 (2024)}.

\bibitem{2025PRA033711}
Y.~Deng, Y.~Fan, and J.~Li,
Enhancement of single-photon purity and brightness
via bound states in the continuum,
\href{https://doi.org/10.1103/wd7y-8n4s}
{Phys.\ Rev.\ A \textbf{112}, 033711 (2025)}.

\bibitem{2026PRXQ020349}
L.~Dong, A.~J.~Shah, P.~Kirton, H.~Alaeian, and S.~Felicetti,
Collective enhancement of photon blockade via two-photon interactions,
\href{https://doi.org/10.1103/l477-z8jr}
{PRX Quantum \textbf{7}, 020349 (2026)}.

\bibitem{2026arXiv2604.02314}
Z.-G.~Lu and X.-Y.~L\"u,
Towards high-brightness perfect photon blockade,
\href{https://arxiv.org/abs/2604.02314}
{arXiv:2604.02314 (2026)}.

\bibitem{2026arXiv2605.21942}
S.~Zhao and P.-B.~Li,
Photon blockade via three-body interactions: toward high-purity
and bright single-photon sources,
\href{https://arxiv.org/abs/2605.21942}
{arXiv:2605.21942 (2026)}.

\bibitem{2018APL093106}
L.~Schweickert, K.~D.~J\"ons, K.~D.~Zeuner,
S.~F.~Covre da Silva, H.~Huang, T.~Lettner,
M.~Reindl, J.~Zichi, R.~Trotta, A.~Rastelli, and V.~Zwiller,
On-demand generation of background-free single photons
from a solid-state source,
\href{https://doi.org/10.1063/1.5020038}
{Appl.\ Phys.\ Lett.\ \textbf{112}, 093106 (2018)}.

\bibitem{2018npjQI43}
L.~Hanschke, K.~A.~Fischer, S.~Appel, D.~Lukin,
J.~Wierzbowski, S.~Sun, R.~Trivedi, J.~Vu\v{c}kovi\'c,
J.~J.~Finley, and K.~M\"uller,
Quantum dot single-photon sources with ultra-low
multi-photon probability,
\href{https://doi.org/10.1038/s41534-018-0092-0}
{npj Quantum Inf.\ \textbf{4}, 43 (2018)}.

\bibitem{2025PRR013251}
S.~Kikura, R.~Asaoka, M.~Koashi, and Y.~Tokunaga,
High-purity single-photon generation based on cavity QED,
\href{https://doi.org/10.1103/PhysRevResearch.7.013251}
{Phys.\ Rev.\ Research \textbf{7}, 013251 (2025)}.

\bibitem{2018PRL060502}
P.~Magnard, P.~Kurpiers, B.~Royer, T.~Walter,
J.-C.~Besse, S.~Gasparinetti, M.~Pechal, J.~Heinsoo,
S.~Storz, A.~Blais, and A.~Wallraff,
Fast and unconditional all-microwave reset of a
superconducting qubit,
\href{https://doi.org/10.1103/PhysRevLett.121.060502}
{Phys.\ Rev.\ Lett.\ \textbf{121}, 060502 (2018)}.

\bibitem{2025PRApplied014012}
J.~Ding, Y.~Li, H.~Wang, G.~Xue, T.~Su,
C.~Wang, W.~Sun, F.~Li, Y.~Zhang, Y.~Gao,
J.~Peng, Z.~H.~Jiang, Y.~Yu, H.~Yu, and F.~Yan,
Multipurpose architecture for fast reset and
protective readout of superconducting qubits,
\href{https://doi.org/10.1103/PhysRevApplied.23.014012}
{Phys.\ Rev.\ Applied \textbf{23}, 014012 (2025)}.

\bibitem{2025PRApplied014013}
G.~Kim, A.~Butler, V.~S.~Ferreira, X.~Zhang,
A.~Hadley, E.~Kim, and O.~Painter,
Fast unconditional reset and leakage reduction
of a tunable superconducting qubit via an
engineered dissipative bath,
\href{https://doi.org/10.1103/6wc6-78y3}
{Phys.\ Rev.\ Applied \textbf{24}, 014013 (2025)}.

\bibitem{2016PRA052119}
A.~Levy, L.~Di\'osi, and R.~Kosloff,
Quantum flywheel,
\href{https://doi.org/10.1103/PhysRevA.93.052119}
{Phys.\ Rev.\ A \textbf{93}, 052119 (2016)}.

\bibitem{2019npjQI100}
M.~Kounalakis, Y.~M.~Blanter, and G.~A.~Steele,
Synthesizing multi-phonon quantum superposition states using
flux-mediated three-body interactions with superconducting qubits,
\href{https://doi.org/10.1038/s41534-019-0219-y}
{npj Quantum Inf.\ \textbf{5}, 100 (2019)}.

\bibitem{2020PRL093603}
C.~J.~Villas-Boas, K.~N.~Tolazzi, B.~Wang,
C.~Ianzano, and G.~Rempe,
Continuous generation of quantum light from a single
ground-state atom in an optical cavity,
\href{https://doi.org/10.1103/PhysRevLett.124.093603}
{Phys.\ Rev.\ Lett.\ \textbf{124}, 093603 (2020)}.

\bibitem{2023OE36796}
X.-C.~Gao, X.-J.~Wu, C.-H.~Bai, S.-X.~Wu,
and C.-S.~Yu,
Photon blockade with a trapped $\Lambda$-type three-level
atom in asymmetrical cavity,
\href{https://doi.org/10.1364/OE.501689}
{Opt.\ Express \textbf{31}, 36796 (2023)}.

\bibitem{1987PRA198}
P.~Zoller, M.~Marte, and D.~F.~Walls,
Quantum jumps in atomic systems,
\href{https://doi.org/10.1103/PhysRevA.35.198}
{Phys.\ Rev.\ A \textbf{35}, 198 (1987)}.

\bibitem{1976CMP119}
G.~Lindblad,
On the generators of quantum dynamical semigroups,
\href{https://doi.org/10.1007/BF01608499}
{Commun.\ Math.\ Phys.\ \textbf{48}, 119 (1976)}.

\bibitem{2023PRA063701}
Y.-M.~Liu, J.~Cheng, H.-F.~Wang, and X.~Yi,
Simultaneous nonreciprocal conventional photon blockades
of two independent optical modes by a two-level system,
\href{https://doi.org/10.1103/PhysRevA.107.063701}
{Phys.\ Rev.\ A \textbf{107}, 063701 (2023)}.

\bibitem{2014SR4887}
A.~C.~Y.~Li, F.~Petruccione, and J.~Koch,
Perturbative approach to Markovian open quantum systems,
\href{https://doi.org/10.1038/srep04887}
{Sci.\ Rep.\ \textbf{4}, 4887 (2014)}.

\bibitem{2023OE12847}
Y.-M.~Liu, J.~Cheng, H.-F.~Wang, and X.~Yi,
Nonreciprocal photon blockade in a spinning optomechanical
system with nonreciprocal coupling,
\href{https://doi.org/10.1364/OE.486102}
{Opt.\ Express \textbf{31}, 12847 (2023)}.

\bibitem{1992PRL580}
J.~Dalibard, Y.~Castin, and K.~M{\o}lmer,
Wave-function approach to dissipative processes in quantum optics,
\href{https://doi.org/10.1103/PhysRevLett.68.580}
{Phys.\ Rev.\ Lett.\ \textbf{68}, 580 (1992)}.

\bibitem{2012JMO1002}
H.~F.~Arnoldus and R.~A.~Riehle,
Waiting times, probabilities and the $Q$ factor of fluorescent photons,
\href{https://doi.org/10.1080/09500340.2012.693634}
{J.\ Mod.\ Opt.\ \textbf{59}, 1002 (2012)}.


\bibitem{1963PR2342}
M.~Lax,
Formal theory of quantum fluctuations from a driven state,
\href{https://doi.org/10.1103/PhysRev.129.2342}
{Phys.\ Rev.\ \textbf{129}, 2342 (1963)}.

\bibitem{2024PRXQ020202}
F.~Campaioli, J.~H.~Cole, and H.~Hapuarachchi,
Quantum master equations: Tips and tricks for quantum optics,
quantum computing, and beyond,
\href{https://doi.org/10.1103/PRXQuantum.5.020202}
{PRX Quantum \textbf{5}, 020202 (2024)}.
\end{thebibliography}
\end{document}